\documentclass[11pt]{article}
\usepackage{graphicx} 

\usepackage[margin=1in]{geometry}

\usepackage{amsmath,amssymb,amsfonts}%
\usepackage{amsthm}%
\usepackage{mathrsfs}%
\usepackage{xcolor}
\usepackage{mathtools}

\usepackage{thmtools}
\usepackage{thm-restate}

\usepackage{hyperref}
\usepackage{cleveref}

\newtheorem{theorem}{Theorem}

\newtheorem{definition}{Definition}
\newtheorem{lemma}{Lemma}
\newtheorem{claim}{Claim}

\newtheorem{observation}{Observation}

\newcommand{\poly}{\operatorname{poly}}
\newcommand{\diam}{D}

\newcommand{\dist}{\operatorname{dist}}

\newcommand{\md}{minor-decomposition}
\newcommand{\Fcal}{\mathcal{F}}
\newcommand{\Ccal}{\mathcal{C}}
\newcommand{\Gcal}{\mathcal{G}}

\newcommand{\Pcal}{\mathcal{P}}
\newcommand{\Acal}{\mathcal{A}}
\newcommand{\Vcal}{\mathcal{V}}
\newcommand{\Ucal}{\mathcal{U}}

\newcommand{\Lcal}{\mathcal{L}}

\newcommand{\Kcal}{\mathcal{K}}

\newcommand{\Mcal}{\mathcal{M}}

\newcommand{\Sbb}{\mathbb{S}}
\newcommand{\Zbb}{\mathbb{Z}}

\newcommand{\CONGEST}{\textsf{CONGEST}}
\newcommand{\LOCAL}{\textsf{LOCAL}}

\newcommand{\ID}{\mathsf{ID}}
 \newcommand{\cc}{\mathsf{cc}}

\newcommand{\port}{\textsf{port}}

\newcommand{\pw}{\mathsf{pw}}
\newcommand{\eg}{\Bar{\gamma}}

\newcommand{\no}{\textit{no}}
\newcommand{\yes}{\textit{yes}}
\newcommand{\reject}{\textsf{reject}}
\newcommand{\accept}{\textsf{accept}}

\usepackage[colorinlistoftodos,prependcaption,textsize=tiny, disable]{todonotes}

\title{A Complexity Trichotomy for Distributed Testing of Minor-Closed Properties in Bounded-Degree Networks}

\author{Yi-Jun Chang\footnote{National University of Singapore. ORCID: 0000-0002-0109-2432. Email: cyijun@nus.edu.sg}  \and Yi-Xuan Lee\footnote{National University of Singapore. ORCID: 0009-0002-9754-9931. Email: r12921065@ntu.edu.tw}}

\date{}

\begin{document}

\maketitle
\begin{abstract}
We study distributed property testing of minor-closed graph properties in the $\CONGEST$ model on bounded-degree networks $G$. Minor-closed properties capture many fundamental graph classes, including planar graphs, series-parallel graphs, and bounded-treewidth graphs. Given a parameter $\epsilon \in (0,1)$ and a minor-closed property $\mathcal{P}$, the goal is to accept every graph $G \in \mathcal{P}$ (i.e., all vertices output \textsf{accept}) and to reject any graph that is $\epsilon$-far from $\mathcal{P}$ (i.e., at least one vertex outputs \textsf{reject}).

Our main contribution is a \emph{complexity trichotomy}, together with an explicit and decidable characterization. We show that every minor-closed property $\mathcal{P}$ falls into exactly one of three classes:
(i) \emph{local}, where property testing can be performed in $O_{\epsilon,\Delta}(1)$ rounds;
(ii) \emph{intermediate}, where the tight round complexity is $\Theta_{\epsilon,\Delta}(\log n)$; or
(iii) \emph{global}, where $\Theta_{\epsilon,\Delta}(D)$ rounds are necessary and sufficient, with $D$ being the diameter of $G$ and $\Delta$ being the maximum degree of $G$.
All upper bounds are achieved in the deterministic $\CONGEST$ model, while all lower bounds hold even in the randomized $\LOCAL$ model. Furthermore, we provide a centralized algorithm that, given the finite list of forbidden minors defining $\mathcal{P}$, determines which of the three classes $\mathcal{P}$ belongs to.
As a corollary, applying our characterization, we show that for any closed surface $\Sigma$, the round complexity of distributed property testing for the class $\Pcal_{\Sigma}$ of graphs embeddable in $\Sigma$ is $\Theta_{\epsilon,\Delta}(\log n)$. Previously, such a bound was known only for the case where $\Sigma$ is the sphere, that is, when $\Pcal_{\Sigma}$ is the class of planar graphs, due to Levi, Medina, and Ron (PODC 2018 \& \emph{Distributed Computing} 2021).
 
\end{abstract}
\thispagestyle{empty}
\newpage
\thispagestyle{empty}
\tableofcontents
\newpage
\pagenumbering{arabic}

\section{Introduction}

We study property testing of minor-closed graph properties on bounded-degree networks in the $\LOCAL$ and $\CONGEST$ models~\cite{linial1992locality,peleg2000distributed} of distributed computing. In these models, the network is represented by an $n$-vertex graph $G = (V, E)$, where each vertex $v \in V$ corresponds to a computing device and each edge $e \in E$ represents a bidirectional communication link. Each vertex $v$ is equipped with a unique identifier $\ID(v)$ of $O(\log n)$ bits. Computation proceeds in synchronous rounds, where in each round the endpoints of every edge may exchange messages. In the $\CONGEST$ model, each message has size $O(\log n)$ bits, whereas in the $\LOCAL$ model, message sizes are unbounded. Vertices may perform arbitrary local computation between rounds.

\paragraph{Minor-closed graph properties.}
Let $G$ and $H$ be graphs. We say that $H$ is a \emph{minor} of $G$, denoted by $H \preceq G$, if $H$ can be obtained from $G$ through a sequence of vertex deletions, edge deletions, and edge contractions. We say that $G$ is \emph{$H$-minor-free} if $H \npreceq G$. Similarly, for any list $\Lcal$ of graphs, we say that $G$ is \emph{$\Lcal$-minor-free} if $H \npreceq G$ for every $H \in \Lcal$.

A \emph{graph property} $\Pcal$ is a set of graphs. A graph property $\Pcal$ is said to be \emph{minor-closed} if for every $G \in \Pcal$ and every graph $H$ with $H \preceq G$, it holds that $H \in \Pcal$; that is, $\Pcal$ is closed under taking minors. Minor-closed properties encompass many fundamental graph classes, including planar graphs, series-parallel graphs, and bounded-treewidth graphs.

The \emph{graph minor theorem} of Robertson and Seymour~\cite{ROBERTSON2004325} states that every minor-closed family $\Pcal$ can be characterized by a \emph{finite} list of forbidden minors $\Lcal$ such that $G \in \Pcal$ if and only if $G$ is $\Lcal$-minor-free. In other words, every minor-closed property admits a finite description by listing a finite number of forbidden minors. For example, the class of planar graphs is minor-closed, and by Wagner's theorem~\cite{kuratowski1930probleme,wagner1937eigenschaft}, a graph is planar if and only if it excludes both $K_5$ and $K_{3,3}$ as minors.

For any minor-closed property $\Pcal$, we denote by $\Lcal(\Pcal)$ its finite list of minor-minimal forbidden minors; that is, the graphs $H \notin \Pcal$ such that every proper minor of $H$ belongs to $\Pcal$. In particular, $G \in \Pcal$ if and only if $G$ is $\Lcal(\Pcal)$-minor-free. The finiteness of $\Lcal(\Pcal)$ follows from the graph minor theorem.  

\paragraph{Distributed property testing.}
Let $G = (V, E)$ be a graph. We say that $G$ satisfies a property $\Pcal$ if $G \in \Pcal$. The goal of property testing is to distinguish between graphs that satisfy $\Pcal$ and those that are far from satisfying it. Formally, given a proximity parameter $\epsilon > 0$, we say that $G$ is \emph{$\epsilon$-far} from having property $\Pcal$ if it cannot be transformed into a graph in $\Pcal$ by adding or removing at most $\epsilon |E|$ edges.

The study of \emph{distributed} property testing was initiated by Censor-Hillel, Fischer, Schwartzman, and Vasudev~\cite{censor2019fast}, who consider the following setting:
\begin{description}
\item[(Completeness)] If $G \in \Pcal$, then all vertices output \textsf{accept}.
\item[(Soundness)] If $G$ is $\epsilon$-far from $\Pcal$, then at least one vertex outputs \textsf{reject}.
\end{description}

While our algorithms are deterministic, prior work has also considered randomized algorithms with \emph{one-sided} error: if $G \in \Pcal$, then all vertices output \textsf{accept}; if $G$ is $\epsilon$-far from $\Pcal$, then with probability at least $1 - 1/\poly(n)$, at least one vertex outputs \textsf{reject}.

We emphasize that all our upper bounds are achieved in the deterministic $\CONGEST$ model, while the matching lower bounds hold even in the randomized $\LOCAL$ model.

\subsection{Testing minor-closed properties}\label{sec:previous-minor}

We begin by reviewing prior work on distributed property testing of minor-closed graph properties.

\paragraph{Property testing via low-diameter decompositions.}
Levi, Medina, and Ron~\cite{LMR21} presented a randomized distributed algorithm for testing planarity in the $\CONGEST$ model that runs in $\epsilon^{-O(1)} \cdot O(\log n)$ rounds, along with a matching $\Omega(\log n)$ lower bound. In fact, the lower bound  $\Omega(\log n)$ applies to any minor-closed graph property $\Pcal$ where the list of forbidden minors $\mathcal{L}(\Pcal)$ does not contain a forest. Moreover, by subdividing each edge into a path of length $\Theta(1/\epsilon)$, this lower bound can be strengthened to $\Omega\left(\frac{\log n}{\epsilon}\right)$~\cite{Cha23}. More concretely, there exists a constant $\epsilon_0 \in (0,1)$ depending only on $\Pcal$ such that testing $\Pcal$ requires $\Omega\left(\frac{\log n}{\epsilon}\right)$ rounds for all $\epsilon < \epsilon_0$, even in the randomized $\LOCAL$ model.

At a high level, their approach combines two key ingredients: low-diameter decompositions and distributed planarity testing. A low-diameter decomposition removes a small fraction of edges so that each remaining connected component has small diameter.

\begin{definition}[$(\epsilon,\delta)$-decomposition]
An \emph{$(\epsilon,\delta)$-decomposition} of a graph $G = (V, E)$ is a partition $\Vcal = \{V_1, \ldots, V_k\}$ of $V$ such that:
\begin{itemize}
\item For each $S \in \Vcal$, the induced subgraph $G[S]$ has diameter $O(\delta)$.
\item Let $E^r = E \setminus \bigcup_{S \in \Vcal} E(G[S])$ be the set of inter-cluster edges. Then $|E^r| \le \epsilon |E|$.
\end{itemize}
\end{definition}

Czygrinow, Ha{\'n}{\'c}kowiak, and Wawrzyniak~\cite{CHW08} showed that an $\left(\epsilon, \epsilon^{-O(1)}\right)$-decomposition of planar graphs can be computed deterministically in $O(\log^* n)$ rounds in the $\LOCAL$ model. In fact, their algorithm extends to all $H$-minor-free graphs. Levi, Medina, and Ron~\cite{LMR21} adapted this construction to the $\CONGEST$ model, obtaining an $\epsilon^{-O(1)} \cdot O(\log n)$-round algorithm.

The $\epsilon$-slack in the property testing framework allows one to ignore all inter-cluster edges $E^r$. It therefore suffices for each cluster $S \in \Vcal$ to locally decide whether $G[S]$ is planar and output \textsf{accept} or \textsf{reject} accordingly. To this end, Levi, Medina, and Ron~\cite{LMR21} employ the distributed planarity testing algorithm of Ghaffari and Haeupler~\cite{ghaffari2016planar}, which runs in $O(D \cdot \min\{D, \log n\})$ rounds on graphs of diameter $D$ in the $\CONGEST$ model.

\paragraph{Property testing via expander decompositions.}
The approach of Levi, Medina, and Ron is tailored to planarity due to its reliance on the distributed planarity testing algorithm of Ghaffari and Haeupler~\cite{ghaffari2016planar}. It is not known whether, for an arbitrary minor-closed property $\mathcal{P}$, one can decide whether $G \in \mathcal{P}$ in nearly diameter rounds in the $\CONGEST$ model.

This obstacle was addressed by Chang and Su~\cite{CS25} using expander decompositions. An \emph{$(\epsilon,\phi)$-expander decomposition} removes at most an $\epsilon$-fraction of the edges such that each remaining connected component has conductance at least $\phi$. Chang and Su~\cite{CS25} showed that any $H$-minor-free graph $G = (V, E)$ with conductance at least $\phi$ contains a vertex $v^\star$ of degree $\Omega(\phi^2) \cdot |V|$. Consequently, using known routing algorithms on expander graphs~\cite{chang2024deterministic,GhaffariKS17,GhaffariL2018}, the entire topology of such a high-conductance component can be efficiently gathered at $v^\star$, where any graph problem, including deciding any minor-closed property, can then be solved locally.

By combining this idea with existing distributed expander decomposition algorithms~\cite{Chang2021triangleJACM,ChangS20}, Chang and Su~\cite{CS25} showed that any minor-closed graph property $\mathcal{P}$ that is \emph{closed under disjoint union} can be tested in $\epsilon^{-O(1)} \cdot n^{o(1)}$ rounds deterministically, or in $\epsilon^{-O(1)} \cdot \log^{O(1)} n$ rounds with high probability in the $\CONGEST$ model. 

 
The bounds of Chang and Su were later improved by Chang~\cite{Cha23}, who developed more efficient decomposition and routing algorithms for $H$-minor-free networks.

\begin{definition}[$(\epsilon,\delta,T)$-decomposition]\label{def: lowdiam-decomp}
An \emph{$(\epsilon,\delta,T)$-decomposition} of a graph $G = (V, E)$ consists of
(i) an $(\epsilon,\delta)$-decomposition $\Vcal = \{V_1, \ldots, V_k\}$ of $G$,
(ii) a designated leader $v_S^* \in V$ for each cluster $S \in \Vcal$, and
(iii) a bit string $B_v$ stored at each vertex $v$, which enables a routing algorithm $\Acal$ that allows every vertex $v \in S$ in every cluster $S \in \Vcal$ to send $\deg(v)$ messages of $O(\log n)$ bits to the leader $v_S^*$ within $T$ rounds, in parallel.
\end{definition}

It was shown~\cite{Cha23} that for any $\epsilon \in (0, \tfrac{1}{2})$ and $\delta = O(1/\epsilon)$, an $(\epsilon,\delta,T)$-decomposition of any $H$-minor-free graph $G$ with maximum degree $\Delta$ can be constructed deterministically in the $\CONGEST$ model in
\begin{equation}
O\left(\frac{\log^* n}{\epsilon} \right)
+ O\left(\frac{1}{\epsilon^5}\left(\log^5 \Delta \log \frac{1}{\epsilon} + \log^6 \frac{1}{\epsilon}\right)\right) \label{myeq}
\end{equation}
rounds, with
\[
T = O\left(\frac{1}{\epsilon^4}\left(\log^5 \Delta \log \frac{1}{\epsilon} + \log^6 \frac{1}{\epsilon}\right)\right).
\]
Using this result, one can test any minor-closed property that is closed under disjoint union deterministically in 
\[
O\left(\frac{\log n}{\epsilon}\right) + \epsilon^{-O(1)}
\]
rounds in \underline{bounded-degree networks}, nearly matching the $\Omega\left(\frac{\log n}{\epsilon}\right)$ lower bound.

The $O\left(\frac{\log n}{\epsilon}\right)$ term arises from a technical caveat: if a low-diameter decomposition designed for $H$-minor-free graphs is applied to a graph that is not $H$-minor-free, then the resulting clustering may contain too many inter-cluster edges without any vertex detecting the violation. To address this issue, an error-detection mechanism~\cite{Cha23,LMR21} is required. Using the \emph{forest decomposition} algorithm of Barenboim and Elkin~\cite{BE10}, this error-detection step can be implemented in  $O\left(\frac{\log n}{\epsilon}\right)$  rounds.

We summarize the complexity bounds of $(\epsilon,\delta,T)$-decompositions with error detection in $H$-minor-free graphs from prior work~\cite{Cha23} as follows.

\begin{lemma}[$(\epsilon,\delta,T)$-decompositions with error detection~{\cite{Cha23}}] \label{lem: lowdiam-decomp}
Given any minor-closed property $\Gcal$ that is not the set of all graphs, there exists a deterministic algorithm in the $\CONGEST$ model running in
\[
O\left(\frac{\log n}{\epsilon} + \frac{1}{\epsilon^5}\left(\log^5 \Delta \log \frac{1}{\epsilon} + \log^6 \frac{1}{\epsilon}\right)\right)
\]
rounds that guarantees one of the following:
\begin{itemize}
    \item The algorithm successfully computes an $(\epsilon,\delta,T)$-decomposition of $G$ for $\delta = O(1/\epsilon)$ and 
    \[
    T = O\left(\frac{1}{\epsilon^4}\left(\log^5 \Delta \log \frac{1}{\epsilon} + \log^6 \frac{1}{\epsilon}\right)\right).
    \]
    \item At least one vertex outputs \textsf{reject}; this can occur only if $G \notin \Gcal$.
\end{itemize}
\end{lemma}

We remark that a \textsf{reject} outcome does not mean that no $(\epsilon,\delta,T)$-decomposition exists. We only require that any \textsf{reject} output is sound: if some vertex outputs \textsf{reject}, then we must have  $G\notin\Gcal$.



The requirement that $\mathcal{P}$ be \emph{closed under disjoint union} is necessary in the approach of Chang and Su~\cite{Cha23,CS25}. Otherwise, it is possible for every cluster in an expander decomposition to satisfy $\mathcal{P}$ while the overall graph $G$ remains far from satisfying $\mathcal{P}$. Indeed, Chang and Su~\cite{CS25} exhibited a minor-closed property $\mathcal{P}$ that is not closed under disjoint union and proved that testing $\mathcal{P}$ requires $\Omega(D)$ rounds, where $D$ denotes the diameter of $G$.

We briefly sketch the lower bound proof. Let $A$ and $B$ be some two constant-size graphs, and let $\Pcal$ be the property of $(A\sqcup B)$-minor-freeness, where $A\sqcup B$ is the disjoint union of $A$ and $B$. 

Construct a graph $G'$ as follows. First, fix a vertex $v_A\in A$, take $\Theta(n)$ copies of $A$, and connect them into a path by linking the corresponding copies of $v_A$. Perform the analogous construction for $B$. Finally, connect the resulting chain of copies of $A$ and the chain of copies of $B$ by a path of length $\Theta(n)$. Chang and Su~\cite{CS25} showed that $A$ and $B$ can be chosen so that neither chain contains $A\sqcup B$ as a minor. Consequently, $G'$ has diameter $D=\Theta(n)$.

Now consider any vertex on the $A$-side of the graph. Unless it communicates with the $B$-side for $\Omega(D)$ rounds, it cannot distinguish $G'$ from the graph obtained by deleting the entire $B$-side. By symmetry, the same argument applies to every vertex on the $B$-side. Since each side by itself satisfies $\Pcal$, every vertex must still output \accept, even though $G'$ is far from satisfying $\mathcal{P}$.

Note, however, that the above construction does not establish an $\Omega(D)$ lower bound for every forbidden minor with multiple connected components. For example, if $H$ is the disjoint union of two copies of the same connected graph, the construction fails to yield the desired lower bound.

\paragraph{Summary.}
The current state of the art for the round complexity of distributed property testing of minor-closed graph properties $\Pcal$  in \underline{bounded-degree networks} is summarized as follows.
\begin{enumerate}    
    \item An upper bound of $O\left(\frac{\log n}{\epsilon}\right) + \epsilon^{-O(1)}$ is known when $\Pcal$ is closed under disjoint union. \label{item-1}
    \item A lower bound of $\Omega\left(\frac{\log n}{\epsilon}\right)$ holds when the list of forbidden minors $\mathcal{L}(\Pcal)$ does not contain a forest. \label{item-2}
    \item There is a minor-closed property $\Pcal$ for which any testing algorithm requires $\Omega(D)$ rounds. \label{item-3}
\end{enumerate}

These results leave two major gaps. First, the complexity of testing minor-closed properties that are not closed under disjoint union remains largely unexplored. So far, the only known result in this regime is an $\Omega(D)$ lower bound for one specific minor-closed graph class. Yet this regime contains many natural and well-studied classes. Examples include graphs embeddable on a fixed surface of positive Euler genus, such as the real projective plane, the torus, and the Klein bottle; $k$-apices of proper minor-closed graph classes; graphs with vertex cover number at most $k$~\cite{DINNEEN20072484}; and graphs with feedback edge number at most $k$. Here, a minor-closed graph class $\Ccal$ is \emph{proper} if it is not the class of all graphs, and a graph is a $k$-apex of $\Ccal$ if deleting at most $k$ vertices turns it into a member of $\Ccal$. Such classes are closely connected to graph modification problems and have been extensively studied in parameterized complexity~\cite{SST23,SST22}.

A second gap remains in the $O_{\epsilon,\Delta}(\log n)$ region: the existing matching lower bound applies only when the finite list of forbidden minors contains no forest. Our main result closes both gaps simultaneously, revealing a sharp trichotomy governed by the structure of the forbidden minors.

\subsection{Complexity trichotomy}

The main contribution of this work is a complete and decidable \emph{complexity trichotomy} for distributed property testing of minor-closed graph properties on bounded-degree networks.  

We begin with a simple observation: a minor-closed property $\Pcal$ is closed under disjoint union if and only if every graph in its forbidden-minor list $\Lcal(\Pcal)$ is connected. Thus, the case not covered by previous upper bounds---properties that are not closed under disjoint union---is exactly the case in which disconnected forbidden minors arise.

This creates a fundamental obstacle for decomposition-based testing. For a disconnected forbidden minor $H = H_1 \sqcup \cdots \sqcup H_k$, 
different components $H_i$ may occur in distant parts of the network. Every individual cluster may therefore appear legal even though the graph globally contains $H$ as a minor.

Chang and Su~\cite{CS25} showed that this phenomenon can force genuinely global communication. For a specific minor-closed property, they proved an $\Omega(D)$-round lower bound by arranging different components of a forbidden minor in widely separated regions. To capture this source of hardness, we introduce the notion of a \emph{hardness witness}: a disconnected forbidden minor whose components can each be repeated arbitrarily many times in a path-like structure without creating any forbidden minor. We show that every such witness yields an $\Omega(D)$ lower bound.

Perhaps more surprisingly, the absence of a hardness witness becomes the key to an efficient algorithm. If no hardness witness exists, then for every disconnected forbidden minor, some component can be repeated only a bounded number of times before a forbidden minor must appear. We exploit this threshold by grouping together a bounded number of nearby clusters: either a forbidden minor becomes detectable within one group, or the exceptional clusters are sparse enough to discard within the $\epsilon$-slack of property testing. This yields an $O_{\epsilon,\Delta}(\log n)$-round deterministic algorithm.

The picture changes further when $\Lcal(\Pcal)$ contains a forest: the complexity drops all the way to constant rounds. Excluding a fixed forest minor forces bounded growth of local neighborhoods, and we show how to turn this structure into a purely local tester. In particular, constant-radius neighborhood checks replace the  logarithmic-round error-detection step, yielding an $O_{\epsilon,\Delta}(1)$-round deterministic algorithm with no dependence on $n$.

Together, these ideas give the following trichotomy.

\begin{theorem}[Complexity trichotomy]\label{thm: the-characterization}
        The round complexity of property testing any minor-closed graph property $\Pcal$ that is not the set of all graphs is characterized as follows: 
    \begin{itemize}
        \item If $\Pcal$ admits a hardness witness, then the complexity is $\Theta_{\epsilon,\Delta}(\diam)$.
        \item If $\Pcal$ does not admit a hardness witness and $\mathcal{L}(\Pcal)$ does not contain a forest, then the complexity is $\Theta_{\epsilon,\Delta}(\log n)$.
        \item If $\Pcal$ does not admit a hardness witness and $\mathcal{L}(\Pcal)$ has a forest, then the complexity is $O_{\epsilon,\Delta}(1)$. 
    \end{itemize}
All upper bounds are achieved in the deterministic $\CONGEST$ model, while all lower bounds hold even in the randomized $\LOCAL$ model.
\end{theorem}

We emphasize that $D = \Omega(\log n)$ on bounded-degree networks, so the three regimes in \Cref{thm: the-characterization} are properly ordered on bounded-degree networks.

In the theorem statement and throughout the paper, we use the notation $O_x(\cdot)$, $\Omega_x(\cdot)$, and $\Theta_x(\cdot)$ to suppress factors that depend only on the parameter $x$, and we write $\Delta$ to denote the maximum degree of $G$. For example, we write $O\left(\frac{1}{\epsilon} \log^* n\right)$ as $O_{\epsilon}(\log^* n)$, and write $O\left(\frac{1}{\epsilon^5}\left(\log^5 \Delta \log \frac{1}{\epsilon} + \log^6 \frac{1}{\epsilon}\right)\right)$ as $O_{\epsilon, \Delta}(1)$.


 
 Next, we introduce the notation needed to define the hardness witness.

\paragraph{Disjoint union of graphs.} For any graphs $H_1$ and $H_2$, we write $H_1 \sqcup H_2$ to denote their disjoint union. For any graph $H$, let $\cc(H)$ denote the number of its connected components. If $H_1, \ldots, H_{\cc(H)}$ are the connected components of $H$, then
\[
H = \bigsqcup_{i=1}^{\cc(H)} H_i.
\]

\paragraph{String notation.}
Let $a = (a_i)_{i=1}^k$ and $b = (b_j)_{j=1}^{\ell}$ be two sequences. We denote by
\[
ab = (a_1, \ldots, a_k, b_1, \ldots, b_{\ell})
\]
their concatenation. 

For two sets of sequences $A$ and $B$, we define
\[
AB = \{\, ab : a \in A,\; b \in B \,\}
\]
to be the set of all concatenations of a sequence in $A$ with a sequence in $B$. 
We also write  \[A^t = \underbrace{A \cdots A}_{t\text{ times}}.\]

\paragraph{Bipolar graphs.}

We define a \emph{bipolar graph} $G$ as a graph together with two distinguished vertices, called its \emph{ports}, denoted by $\port_1(G)$ and $\port_2(G)$. The two ports are not required to be distinct.

A sequence of bipolar graphs $(G_1, \ldots, G_k)$ is also viewed as a bipolar graph $S$ obtained by adding an edge between $\port_2(G_{i-1})$ and $\port_1(G_i)$ for each $i = 2, \ldots, k$. By a slight abuse of notation, we write $S = (G_1, \ldots, G_k)$, and denote by $S[i]$ the $i$th bipolar graph $G_i$ in the sequence. The two ports of $S$ are  $\port_1(S) = \port_1(S[1])$ and $\port_2(S) = \port_2(S[k])$. 

For any graph $G$, let $X(G)$ denote the set of bipolar graphs obtained by selecting an ordered pair of vertices of $G$ as ports, where the two ports are not required to be distinct.

\begin{restatable}[Hardness witness]{definition}{defHardWit}\label{def: HardWit}
Let $\Lcal$ be a list of forbidden minors, and let $H \in \Lcal$.  We say that $H$ is a \emph{hardness witness} for $\Lcal$ if the following conditions hold:
\begin{itemize}
    \item $H$ has at least two connected components.
    \item For every integer $t \in \Zbb_{>0}$ and every connected component $H'$ of $H$, there exists an $\Lcal$-minor-free graph in $X(H')^t$.
\end{itemize}
\end{restatable}

We say that a minor-closed property $\Pcal$ admits a hardness witness if there exists a hardness witness for $\Lcal(\Pcal)$. Informally, this means that there is a forbidden minor $H \in \Lcal(\Pcal)$ with at least two connected components such that, for each connected component $H'$ of $H$, one can concatenate arbitrarily many copies of $H'$ into a path-like structure that avoids any forbidden minor.


\subsection{Technical overview}
We next outline the three main results underlying the trichotomy and the new ideas behind their proofs.


\begin{restatable}[Algorithm for any minor-closed property]{theorem}{diamUpper}\label{thm: general-diam-upper}
For any minor-closed property $\Pcal$, there exists a deterministic algorithm for testing $\Pcal$ in the $\CONGEST$ model with round complexity
\[
O\left(\diam + \frac{ \log^* n}{\epsilon}
+ \frac{1}{\epsilon^5}\left(\log^5 \Delta \log \frac{1}{\epsilon} + \log^6 \frac{1}{\epsilon}\right)\right).
\]
\end{restatable}

 Since the diameter of any graph satisfies $\diam = \Omega(\log_{\Delta} n)$, the term $O\left(\frac{\log^* n}{\epsilon}  \right)$ can be upper bounded by $O\left(\frac{\log \Delta}{\epsilon} \cdot \diam\right)$. Hence, the bound in \Cref{thm: general-diam-upper} can be expressed as $O_{\epsilon,\Delta}(\diam)$.

We prove \Cref{thm: general-diam-upper} in \Cref{sec: general-diam-alg}. We briefly outline the proof idea. Fix a forbidden minor $H \in \Lcal(\Pcal)$. To test $H$-minor-freeness, we first run the $(\epsilon,\delta,T)$-decomposition algorithm from \Cref{lem: lowdiam-decomp}. For each cluster $S$, we route the topology of the induced subgraph $G[S]$ to its designated leader $v_S^*$.

Write $H = \bigsqcup_{i=1}^{\cc(H)} H_i$, where each $H_i$ is a connected component of $H$. For every subset $I \subseteq [\cc(H)]$, the leader $v_S^*$ locally checks whether $\bigsqcup_{i \in I} H_i$ is a minor of $G[S]$. We then aggregate this information across clusters along a BFS tree using a dynamic programming procedure, allowing the root to determine whether the graph obtained by removing all inter-cluster edges is $H$-minor-free.

This proof strategy is similar to the $O(\log n)$-bit local certification scheme of Esperet and Norin~\cite{EN22} for property testing of minor-closed properties. Both approaches use the same dynamic programming procedure to verify $H$-minor-freeness of the graph after removing inter-cluster edges. A difference is that our algorithm explicitly executes this dynamic program over a BFS tree in $O(D)$ rounds, whereas their scheme encodes its execution using $O(\log n)$-bit labels. Moreover, their approach relies on a different clustering, in which each cluster has bounded treedepth.

We next show that this diameter dependence is unavoidable whenever a hardness witness exists.

\begin{restatable}[Hardness witness $\rightarrow$ lower bound]{theorem}{lowerbound}\label{thm:lower}
If a minor-closed graph property $\Pcal$ admits a hardness witness, then there exists a constant $\epsilon_0 \in (0,1)$ depending only on $\Pcal$ such that testing $\Pcal$ requires $\Omega(\diam)$ rounds for all $\epsilon < \epsilon_0$ in the randomized $\LOCAL$ model.
\end{restatable}

We prove \Cref{thm:lower} in \Cref{sec: lower}. We briefly outline the proof idea. Let $H$ be a hardness witness for $\Lcal$, and write $H = \bigsqcup_{i=1}^{\cc(H)} H_i$, where each $H_i$ is a connected component of $H$. We construct $\cc(H)$ segments, where the $i$th segment is obtained by concatenating many copies of $H_i$. These segments are then connected by long paths. By construction, the resulting graph is far from being $H$-minor-free. However, since $H$ is a hardness witness, each segment can be made $\Lcal$-minor-free. Consequently, from the local perspective of any vertex $v$, the graph is indistinguishable from one that is $\Lcal$-minor-free, even though it is globally far from satisfying the property.

We next show that closure under disjoint union is far from necessary for efficient property testing. The absence of a hardness witness alone suffices for an $O_{\epsilon,\Delta}(\log n)$-round algorithm.

\begin{restatable}[No hardness witness $\rightarrow$ efficient algorithm]{theorem}{thmEfficient}\label{thm: efficient}
If $\Pcal$ does not admit a hardness witness, then there exists a deterministic algorithm for testing $\Pcal$ in the $\CONGEST$ model with round complexity
\[
O\left(\frac{\log n}{\epsilon}\right) + e^{\Delta^{O\left(\frac{1}{\epsilon}\right)}}.
\]
Moreover, if $\Lcal(\Pcal)$ contains at least one forest, then the complexity can be further improved to
\[
e^{e^{O_{\Delta}\left(\frac{\log \frac{1}{\epsilon}}{\epsilon}\right)}}.
\]
\end{restatable}

We prove \Cref{thm: efficient} in \Cref{sec: efficient}. The algorithm begins with an $(\epsilon,\delta,T)$-decomposition from \Cref{lem: lowdiam-decomp}. Our key new step is to introduce a \emph{second level} of clustering, allowing us to reason jointly about several nearby clusters rather than testing each cluster in isolation as in previous decomposition-based approaches~\cite{Cha23,CS25,LMR21}. Specifically, we consider a ruling set of the cluster graph: each cluster in the ruling set serves as a group center, and every remaining cluster joins the group of its nearest center.

The absence of a hardness witness now yields the key dichotomy behind the algorithm. Fix any forbidden minor $H$, and write $H = \bigsqcup_{i=1}^{\cc(H)} H_i$, where each $H_i$ is a connected component of $H$. Since $H$ is not a hardness witness, there exists a connected component $H_i\subseteq H$ such that every sufficiently long string of copies of $H_i$ contains a forbidden minor. If a group contains sufficiently many clusters in which $H_i$ appears as a minor,  then the group must contain a forbidden minor and can output \textsf{reject}. Otherwise, only few clusters contain $H_i$ as a minor, and their edges can be discarded within the $\epsilon$-slack allowed by property testing. In this case, the group can safely output \textsf{accept}. This yields an $O_{\epsilon,\Delta}(\log n)$-round algorithm. We emphasize that the ruling set is used solely for the analysis and need not be explicitly constructed by the algorithm.

For the second part of \Cref{thm: efficient}, we show that if $\Lcal(\Pcal)$ contains a forest, then the round complexity can be improved to $O_{\epsilon,\Delta}(1)$. A crucial observation is that an \emph{explicit construction} of the two-level clustering is unnecessary: instead, each vertex can gather its local neighborhood up to a certain radius and decide locally whether it detects a forbidden minor, and the existence of the required clustering is only used \emph{implicitly} in the analysis. This approach succeeds as long as a suitable low-diameter decomposition \emph{exists}. Consequently, only the error-detection component of \Cref{lem: lowdiam-decomp} is needed: if such a decomposition does not exist, some vertex must output \textsf{reject}.

To obtain an $O_{\epsilon,\Delta}(1)$-round algorithm, the key is that graphs excluding a fixed forest minor have bounded local growth: the size of every radius-$d$ neighborhood is polynomial in $d$~\cite{Cha23a}. We show that if this bounded-growth condition holds locally up to radius $O\left(\frac{\log \frac{1}{\epsilon}}{\epsilon}\right)$ around every vertex, then a suitable low-diameter decomposition exists. Consequently, the error-detection component can be implemented in $O_{\epsilon,\Delta}(1)$ rounds by having each vertex gather its local neighborhood.

We now prove \Cref{thm: the-characterization} by combining \Cref{thm: general-diam-upper,thm:lower,thm: efficient} with the $\Omega\left(\frac{\log n}{\epsilon}\right)$ lower bound from prior work (\Cref{item-2})~\cite{Cha23,LMR21}.

\begin{proof}[Proof of \Cref{thm: the-characterization}]
If $\Pcal$ admits a hardness witness, then the round complexity is $\Theta_{\epsilon,\Delta}(\diam)$, by combining the upper bound from \Cref{thm: general-diam-upper} with the lower bound from \Cref{thm:lower}. As noted earlier, the upper bound of \Cref{thm: general-diam-upper} can be written as $O_{\epsilon,\Delta}(\diam)$ since $\diam = \Omega(\log_{\Delta} n)$.

If $\Pcal$ does not admit a hardness witness and $\Lcal(\Pcal)$ does not contain a forest, then the complexity is $\Theta_{\epsilon,\Delta}(\log n)$, by combining the upper bound from \Cref{thm: efficient} with the $\Omega\left(\frac{\log n}{\epsilon}\right)$ lower bound from prior work (\Cref{item-2})~\cite{Cha23,LMR21}.

If $\Pcal$ does not admit a hardness witness and $\Lcal(\Pcal)$ contains a forest, then the complexity is $O_{\epsilon,\Delta}(1)$ by \Cref{thm: efficient}.
\end{proof}

\paragraph{Decidability.}
Our complexity trichotomy is accompanied by a \emph{decidable} characterization. Given a finite list of forbidden minors $\Lcal$ defining a minor-closed graph property $\Pcal$, we can determine whether the round complexity of testing $\Pcal$ is $\Theta_{\epsilon,\Delta}(\diam)$, $\Theta_{\epsilon,\Delta}(\log n)$, or $O_{\epsilon,\Delta}(1)$. Thus, the complexity class can be \emph{determined algorithmically}, rather than merely described by an abstract characterization. While a finite list of forbidden minors remains unknown for many minor-closed graph classes, whenever such a list is available, our theorem yields a fully automatic complexity classification. We do not claim that this is generally practical, as obtaining the finite list of forbidden minors itself can be difficult.

In view of our trichotomy, it suffices to determine whether $\Lcal$ admits a hardness witness, since whether $\Lcal$ contains a forest can be checked in linear time by testing each input graph for being a forest.

\begin{restatable}[Decidability]{theorem}{decidable}\label{thm:decidable}
It is decidable whether a given finite list of forbidden minors $\Lcal$ admits a hardness witness.
\end{restatable}

We prove \Cref{thm:decidable} in \Cref{sec:decidable}. The main idea is to view the bipolar graphs in $X(H')^t$ as strings over the alphabet $X(H')$, and to show that the presence of a forbidden minor in such strings can be decided by a finite automaton. By a pumping lemma argument, there exists a threshold $t_0$ such that, to verify whether for every $t \in \Zbb_{>0}$ there exists an $\Lcal$-minor-free graph in $X(H')^t$, it suffices to check all $t \le t_0$. Moreover, this threshold $t_0$ is computable from the input $\Lcal$.

Interestingly, pumping lemma arguments have also been used to establish decidability results in distributed graph algorithms~\cite{akbari2025online,balliu2019distributed,balliu_et_al:LIPIcs.DISC.2023.7,balliu2021almost,chang:LIPIcs.DISC.2020.18,chang2019time,dhar_et_al:LIPIcs.OPODIS.2024.27}. In those works, the pumping lemma is applied to classify the  \emph{locally checkable labeling} problems into complexity classes, whereas in our setting, it is used for testing minor-closed graph properties, which is inherently a \emph{global} problem.

\paragraph{Graphs on surfaces.}
As a concrete application of the trichotomy, we completely determine the round complexity of testing the class $\Pcal_\Sigma$ of graphs embeddable in any fixed surface $\Sigma$ to be $\Theta_{\epsilon,\Delta}(\log n)$. Previously, such a bound was known only for the case where $\Sigma$ is the sphere, that is, when $\Pcal_{\Sigma}$ is the class of planar graphs, due to Levi, Medina, and Ron~\cite{LMR21}.

\begin{restatable}[Graphs on surfaces]{theorem}{surface}\label{cor: testing-embeddability}
For any closed surface $\Sigma$, the round complexity of distributed property testing for the class of graphs embeddable in $\Sigma$ is $\Theta_{\epsilon,\Delta}(\log n)$.
\end{restatable}

We prove \Cref{cor: testing-embeddability} in \Cref{sec:surface}. Using the fact that genus is additive over $2$-vertex-connected components, we infer that the class of graphs embeddable in a fixed surface does not admit a hardness witness. Moreover, since every forest is embeddable in any surface, we conclude that the correct complexity class is $\Theta_{\epsilon,\Delta}(\log n)$.

One limitation of applying the trichotomy directly is that our $O_{\epsilon,\Delta}(\log n)$-round tester requires knowledge of the forbidden minor set $\Lcal(\Pcal)$. This is problematic even for the torus, whose complete list of forbidden minors is not known. We therefore develop an alternative tester for embeddability on any fixed surface that achieves the same asymptotic round complexity without any knowledge of $\Lcal(\Pcal)$.

\begin{restatable}[Alternative algorithm]{theorem}{alternative}\label{thm: embeddability-alt}
    For any closed surface $\Sigma$, the class of graphs that can be embedded in $\Sigma$ can be tested in $O\left(\frac{\log n}{\epsilon}\right) + e^{\Delta^{O\left(\frac{1}{\epsilon}\right)}}$ rounds without knowing the list of forbidden minors.
\end{restatable}

\subsection{Related work}

The study of distributed property testing was initiated by Censor-Hillel, Fischer, Schwartzman, and Vasudev~\cite{censor2019fast}, who considered fundamental properties such as triangle-freeness, cycle-freeness, and bipartiteness. Since then, the scope of the field has expanded to include minor-closed graph properties~\cite{Cha23,CS25,LMR21} and beyond. In particular, distributed property testing has been studied for subgraph-freeness~\cite{even_et_al:LIPIcs.DISC.2017.15,fraigniaud2016distributed}, conductance~\cite{batu2024all,fichtenberger2018two,maus2025distributed}, and graph isomorphism~\cite{levi_et_al:LIPIcs.APPROX/RANDOM.2020.19}.

Property testing of minor-closed graph properties has also been extensively studied in the centralized setting. In the \emph{bounded-degree} query model, where the input graph has maximum degree at most $d$ and complexity is measured by the number of adjacency-list queries, Benjamini, Schramm, and Shapira~\cite{benjamini2008every} showed that every minor-closed property is testable with \emph{two-sided} error, with a number of queries depending on $\epsilon$ and $d$, but independent of $n$. Subsequent work focused on improving the dependence on $\epsilon$ and $d$, notably via \emph{partition oracles}~\cite{HKNO09,LeviRon13}. 

A sequence of works by Kumar, Seshadhri, and Stolman then led to major advances. They first gave an $n^{1/2+o(1)}$-query tester for all minor-closed properties with \emph{one-sided} error~\cite{KSS18}, and subsequently obtained a $\poly(d,\epsilon^{-1})$-query tester with \emph{two-sided} error~\cite{KSS19}, resolving the problem of achieving polynomial dependence on $d$ and $\epsilon^{-1}$. They also developed $\poly(d,\epsilon^{-1})$-time partition oracles~\cite{KSS21}.

Minor-closed properties have also been studied in the area of \emph{local certification}, where a centralized prover assigns a proof to each vertex, and after one round of communication, each vertex decides whether to \textsf{accept} or \textsf{reject}. In the \emph{approximate} setting, every vertex must output \textsf{accept} when the graph satisfies the desired property, whereas at least one vertex must output \textsf{reject} if the graph is far from satisfying it. Under this relaxed requirement, Esperet and Norin~\cite{EN22} showed that every minor-closed property admits an approximate certification scheme with $O(\log n)$-bit proofs, improving upon a previous result by Elek~\cite{elek2022planarity}, which established this bound only for properties closed under disjoint union.

There is also a large body of work on designing distributed algorithms for networks belonging to minor-closed graph classes in the $\CONGEST$ model. For example, on planar networks, efficient distributed algorithms have been developed for depth-first search~\cite{ghaffari2017near}, diameter computation~\cite{li2019planar}, reachability~\cite{parter2020distributed}, and maximum flow~\cite{abd2025distributed}. More generally, minor-closed graph classes admit low-congestion shortcuts, which enable fast distributed algorithms for a wide range of problems~\cite{ghaffari2016distributed,ghaffari2021low,haeupler2016low,haeupler2016near,haeupler2018minor}. In addition, efficient distributed tree decomposition algorithms have been developed for bounded-treewidth networks, with further applications to algorithm design~\cite{IzumiSPAA22}.

\section{Preliminaries}\label{sec:Prelim}

Throughout the paper, a \emph{clustering} $\Ccal = \{V_i\}_{i=1}^k$ of a graph $G$ is a partition of the vertex set $V(G)$ into disjoint subsets such that $V(G) = \bigcup_{i=1}^k V_i$ and each $V_i$ induces a \emph{connected} subgraph.

\paragraph{Cluster graph.}
The \emph{cluster graph} $G/\Ccal$ is defined as follows. Its vertex set is $\Ccal$, and two distinct clusters $S_1 \in \Ccal$ and $S_2 \in \Ccal$ are adjacent in $G/\Ccal$ if there exists an edge in $G$ with one endpoint in $S_1$ and the other in $S_2$.

Equivalently, $G/\Ccal$ can be viewed as the graph obtained from $G$ by contracting each cluster in $\Ccal$ into a single vertex.

\paragraph{Minor decomposition.}
Let $\Ccal$ be a clustering of $G$. Observe that if a graph $H$ is isomorphic to a subgraph of the cluster graph $G/\Ccal$, then $H$ is a minor of $G$. Motivated by this, we say that $(\Ccal,\pi)$ is an $H$-\emph{\md} of $G$ if $\pi:V(H)\to\Ccal$ is a \emph{bijection} such that for every edge $\{u,v\}\in E(H)$, there is an edge between $\pi(u)$ and $\pi(v)$ in $G/\Ccal$ (the converse need not hold). By a slight abuse of notation, we also say that $\Ccal$ is an $H$-\emph{\md} of $G$ if there exists a mapping $\pi$ such that $(\Ccal,\pi)$ is an $H$-\emph{\md} of $G$.

We have the following folklore characterization.

\begin{observation}[$H \preceq G \Leftrightarrow \exists$ $H$-{\md} of $G$]\label{lem: prel-md}
For any graph $H$ and any \underline{connected} graph $G$, $H$ is a minor of $G$ if and only if there exists an $H$-{\md} of $G$.
\end{observation}
\begin{proof}
Suppose that there exists an $H$-\md\ $(\Ccal,\pi)$ of $G$. Since each cluster in $\Ccal$ is connected, a sequence of edge contractions transforms $G$ into the cluster graph $G/\Ccal$. By definition of an $H$-\md, $H$ is isomorphic to a subgraph of $G/\Ccal$, so $H$ is a minor of $G$.

Conversely, suppose that $H$ is a minor of a connected graph $G$. Then $H$ can be obtained from $G$ by vertex deletions, edge deletions, and edge contractions. Perform all deletions first, and let $G'$ be the resulting subgraph. Thus $H$ is obtained from $G'$ by edge contractions.

Let $\Ccal'$ be the partition of $V(G')$ induced by these contractions, i.e., two vertices lie in the same cluster if they are merged. Then each cluster in $\Ccal'$ is connected, and $H$ is isomorphic to $G'/\Ccal'$.

Extend $\Ccal'$ to a clustering $\Ccal$ of $G$ by iteratively assigning each vertex of $V(G)\setminus V(G')$ to a neighboring cluster; this is possible since $G$ is connected. Then $G/\Ccal$ is obtained from $G'/\Ccal'$ by adding edges, and hence contains a subgraph isomorphic to $H$. Therefore, there exists a bijection $\pi:V(H)\to\Ccal$ such that $(\Ccal,\pi)$ is an $H$-\md\ of $G$.
\end{proof}

\paragraph{Roles in a minor decomposition.} Given an $H$-\md\ $(\Ccal,\pi)$, for any vertex $v \in V(H)$, we say that a cluster $S \in \Ccal$ \emph{plays the role of} $v$ if $S = \pi(v)$, and that a vertex $u \in V(G)$ \emph{plays the role of} $v$ if $u$ belongs to a cluster that plays the role of $v$.

\section{Algorithm for any minor-closed property}\label{sec: general-diam-alg}
In this section, we present a general algorithm for testing any minor-closed property $\Pcal$ in $O_{\epsilon,\Delta}(\diam)$ rounds.

\diamUpper*

\begin{proof}
Let $\Lcal=\Lcal(\Pcal)$ be the list of forbidden minors. For each $H\in\Lcal$, write 
\[
H = \bigsqcup_{i=1}^{\cc(H)} H_i,
\]
where each $H_i$ is a connected component of $H$. Let
\[
\Xi(H)=\left\{ \bigsqcup_{i \in I} H_i \, : \, \emptyset \neq I \subseteq [\cc(H)]  \right\}.
\]
That is, $\Xi(H)$ is the set of subgraphs of $H$ obtained by removing some connected components. In particular, if $H$ is connected, then $\Xi(H)=\{H\}$.

\paragraph{Clustering.}
We first execute the $(\epsilon,\delta,T)$-decomposition algorithm from \Cref{lem: lowdiam-decomp} with $\delta=O(\frac{1}{\epsilon})$ and 
\[
T=O\left(\frac{1}{\epsilon^4}\left(\log^5\Delta\log\frac{1}{\epsilon}+\log^6\frac{1}{\epsilon}\right)\right)
\]
on the input graph $G=(V,E)$, obtaining a clustering $\Vcal$. For each cluster $S\in\Vcal$, we route the topology of $G[S]$ to its designated leader $v_S^*$ in $T$ rounds. Each leader $v_S^*$ then determines locally, for every $H'\in \Xi(H)$, whether $H'$ is a minor of $G[S]$, and records the result in a Boolean array $A_S^H$ indexed by $\Xi(H)$.

In $O(\diam)$ rounds, we construct a BFS tree $T'$ of $G$. For each vertex $v$, let $T'_v$ denote the subtree of $T'$ rooted at $v$, and define
\[
C_v=\{S\in\Vcal \, : \, v_S^* \in T'_v\}
\]
to be the set of clusters whose leaders lie in $T'_v$.

\paragraph{Dynamic programming.}
Let $E^r \subseteq E$ be the set of inter-cluster edges. Our goal is to determine whether $H$ is a minor of $G\setminus E^r$. This can be done via a bottom-up dynamic program over $T'$.

For each vertex $v$, we compute a Boolean array $A_v^H$ indexed by $\Xi(H)$ such that $A_v^H(H')=1$ if and only if $H'$ is a minor of the graph
\[
\bigsqcup_{S \in C_v} G[S],
\]
i.e., the disjoint union of clusters whose leaders lie in $T'_v$.

The array $A_v^H$ can be computed from the following inputs:
\begin{itemize}
    \item The arrays $A_u^H$ for children $u$ of $v$ in $T'$. 
    \item The arrays $A_S^H$ for clusters $S$ with $v_S^* = v$.  Recall that $A_S^H$ is the Boolean array, computed by $v$ during the clustering phase, that records for each $H' \in \Xi(H)$ whether $H'$ is a minor of $G[S]$.
\end{itemize}
Specifically, for $H'=\bigsqcup_{i\in I} H_i \in \Xi(H)$, we set $A_v^H(H')=1$ if there exists a partition $I=I_1\cup\cdots\cup I_k$ such that for each $j$, there is a \emph{distinct} array among the above inputs whose entry corresponding to $\bigsqcup_{i\in I_j} H_i$ equals $1$.

Since each array has constant size, all values $A_v^H$ can be computed in $O(\diam)$ rounds via a bottom-up traversal of $T'$. In particular, the root $r$ can determine whether $H$ is a minor of $G\setminus E^r$, and broadcast the result to all vertices in $O(\diam)$ rounds.

The vertices output \textsf{accept} if and only if $G\setminus E^r$ is $H$-minor-free for all $H\in\Lcal$.

\paragraph{Correctness.}
If $G\in\Pcal$, then $G$ contains no $H\in\Lcal$ as a minor. Hence $G\setminus E^r$ is also $H$-minor-free for all $H\in\Lcal$, and all vertices output \textsf{accept}. Conversely, if all vertices output \textsf{accept}, then $G\setminus E^r$ is $H$-minor-free for all $H\in\Lcal$, which implies that $G$ is not $\epsilon$-far from being $\Lcal$-minor-free. Taking the contrapositive, if $G$ is $\epsilon$-far from being $\Lcal$-minor-free, then at least one vertex outputs \textsf{reject}.

\paragraph{Complexity.}
Since $|\Lcal| = O(1)$, the dynamic programming phase takes $O(\diam)$ rounds. 

By \Cref{lem: lowdiam-decomp}, the decomposition and routing require
\[
O\left(\frac{\log n}{\epsilon} + \frac{1}{\epsilon^5}\left(\log^5 \Delta \log \frac{1}{\epsilon} + \log^6 \frac{1}{\epsilon}\right)\right)
\]
rounds. As discussed in \Cref{sec:previous-minor}, the $O\left(\frac{\log n}{\epsilon}\right)$ term arises solely from \emph{error detection}, namely checking whether $|E^r| \le \epsilon |E|$. Without this error detection step, this term can be replaced by the smaller bound $O\left(\frac{\log^\ast n}{\epsilon}\right)$~\cite{Cha23}, see \Cref{myeq}.

Instead of performing the $O\left(\frac{\log n}{\epsilon}\right)$-round error detection, we use $O(\diam)$ rounds to explicitly verify whether $|E^r| \le \epsilon |E|$.

Thus, the overall round complexity is
\[
O\left(\diam + \frac{\log^\ast n}{\epsilon} + \frac{1}{\epsilon^5}\left(\log^5 \Delta \log \frac{1}{\epsilon} + \log^6 \frac{1}{\epsilon}\right)\right).
\]

\end{proof}

\section{Lower bound via a hardness witness}\label{sec: lower}

In this section, we prove \Cref{thm:lower}. We begin by recalling the definition of a hardness witness and the statement of \Cref{thm:lower}. We also recall that, for any graph $G$, $X(G)^t$ denotes the set of graphs obtained by concatenating $t$ copies of $G$ into a sequence, with arbitrary choices of the ports used for the concatenations.

\defHardWit*

\lowerbound*


\paragraph{Fooling set.}
Given a property $\Pcal$ and a proximity parameter $\epsilon$, we call a graph $G$ a \yes-instance if $G \in \Pcal$, and a \no-instance if it is $\epsilon$-far from satisfying $\Pcal$.

To prove a $t$-round lower bound, we construct a fooling set consisting of one \no-instance and several \yes-instances that are locally indistinguishable. Specifically, for every vertex in the \no-instance, there exists a \yes-instance containing a vertex with an identical local view, unless one explores beyond radius $t$.

In the subsequent discussion, the radius-$t$ \emph{view} of a vertex $v$ is defined as the subgraph induced by its radius-$t$ neighborhood, with $v$ designated as the distinguished vertex.

Formally, we say that $\Pcal$ admits a \emph{$t$-hop fooling set} if there exists a collection of graphs comprising a \no-instance $G$ and \yes-instances $\{G_i\}_{i=1}^k$ such that for every vertex $v \in V(G)$, there exist an index $i \in [k]$ and a vertex $u \in V(G_i)$ whose radius-$t$ view in $G_i$ is isomorphic to the radius-$t$ view of $v$ in $G$, via an isomorphism that maps $u$ to $v$.

\begin{lemma}[Hardness witness $\rightarrow$ fooling set]\label{claim: fooling-set-construction} 
If a minor-closed graph property $\Pcal$ admits a hardness witness, then there exists a constant $\epsilon_0 \in (0,1)$, depending only on $\Pcal$, such that for every $\epsilon \in (0, \epsilon_0)$ and every integer $t \in \Zbb_{>0}$, $\Pcal$ admits a $t$-hop fooling set consisting of graphs of diameter $\Theta(t)$.
\end{lemma}

The lower bound follows immediately from \Cref{claim: fooling-set-construction}.

\begin{proof}[Proof of \Cref{thm:lower}]
Suppose that $\Pcal$ admits a hardness witness. Fix any $\epsilon \in (0, \epsilon_0)$, where $\epsilon_0 \in (0,1)$ is given by \Cref{claim: fooling-set-construction}. For any integer $t \in \Zbb_{>0}$, \Cref{claim: fooling-set-construction} guarantees a $t$-hop fooling set consisting of a \no-instance $G$ and \yes-instances $\{G_i\}_{i=1}^k$, all with diameter $D = \Theta(t)$.

Assume for contradiction that there exists a property testing algorithm $\Acal$ for $\Pcal$ with parameter $\epsilon$ that runs in $o(\diam)$ rounds. Choose $t$ sufficiently large so that the running time of $\Acal$ on the graphs in the fooling set is less than $t$ rounds.

Consider the \no-instance $G$. Fix an arbitrary assignment of distinct identifiers to its vertices. Consider any vertex $v\in V(G)$.
By the definition of a fooling set, there exist a \yes-instance $G_i$ and a vertex $u\in V(G_i)$ such that the radius-$t$ views of $v$ in $G$ and $u$ in $G_i$ are isomorphic.

Let $G_v$ be a copy of $G_i$ whose vertices are assigned identifiers as follows. Using the above isomorphism, assign to each vertex in the radius-$t$
neighborhood of $u$ the identifier of its corresponding vertex in the radius-$t$ neighborhood of $v$ and replace the identifier of $u$ with the identifier of $v$.
Assign arbitrary distinct identifiers to all remaining vertices of $G_v$.

By correctness of $\Acal$, every vertex in $G_v$ must output \textsf{accept} with probability $1$. In particular, $v$ outputs \textsf{accept} with probability $1$, and its radius-$t$ view in $G_v$ is identical to its radius-$t$ view in $G$. This holds for every vertex $v\in G$. Consequently, when $\Acal$ is run on the \no-instance $G$, all vertices output \textsf{accept} with probability $1$. This contradicts the correctness of $\Acal$, so any such algorithm must use $\Omega(\diam)$ rounds.
\end{proof}

For the rest of the section, we prove \Cref{claim: fooling-set-construction}.

\begin{proof}[Proof of \Cref{claim: fooling-set-construction}]
Let $H$ be a hardness witness of $\Pcal$. Then we can write
\[
H=\bigsqcup_{i=1}^{\cc(H)} H_i,
\]
where $\cc(H)\ge 2$ and each $H_i$ is a connected component of $H$.

Moreover, for every integer $t\in \Zbb_{>0}$ and every $i\in[\cc(H)]$, there exists a bipolar graph $G_i \in X(H_i)^{5t+2}$ such that $G_i$ is $\Lcal$-minor-free. Viewing $G_i$ as a sequence of $5t+2$ bipolar graphs from $X(H_i)$, we denote by $G_i[j]\in X(H_i)$ the $j$th graph in the sequence.

Let $\hat{P}_x$ denote the bipolar graph obtained from a path on $x$ vertices, where the two endpoints serve as ports.
For each $G_i$, define a bipolar graph $H_i'$ by contracting the first $2t+1$ and the last $2t+1$ copies of $H_i$ into single vertices. Formally,
\[
H_i' = \hat{P}_{2t+1} \,\left(G_i[j]\right)_{j=2t+2}^{3t+1} \,\hat{P}_{2t+1}.
\]
Since $H_i'$ is a minor of $G_i$, $H_i'$ is $\Lcal$-minor-free. Now define
\[
H' = \left(H_i'\right)_{i=1}^{\cc(H)}
\]
as the bipolar graph obtained by concatenating $H_1',\ldots,H_{\cc(H)}'$.

Let $h$ be the number of edges in $H$, and set
\[
\epsilon_0 = \frac{1}{(8+h)\cdot \cc(H)}.
\]
We claim that for every $\epsilon < \epsilon_0$, the set
\[
\left\{H', H_1', \ldots, H_{\cc(H)}'\right\}
\]
forms a $t$-hop fooling set. Observe that all graphs in this set have diameter $\Theta(t)$, as required.

\paragraph{Analysis.}
By construction and the assumption $\cc(H)\ge 2$, all of $H_1',\ldots,H_{\cc(H)}'$ are \yes-instances, as they are $\Lcal$-minor-free. Thus, it suffices to show that $H'$ is a \no-instance and that for every vertex $u\in V(H')$, there exists some $i\in[\cc(H)]$ and a vertex $v\in V(H_i')$ such that the radius-$t$ views of $u$ and $v$ are identical.

First, observe that $H_i'$ contains at most
\[
ht + (t-1) + 2(2t+1) = ht + 5t + 1
\]
edges, so $H'$ contains at most
\[
(ht+5t+1)\cc(H) + (\cc(H)-1) = (ht+5t+2)\cc(H) - 1 \le t(8+h)\cc(H)
\]
edges.


By construction, $H'$ contains $t$ copies of $H_i$ for every $i \in \cc(H)$. To make $H'$ $\Lcal$-minor-free, all copies of $H_i$ must be destroyed for at least one $i \in \cc(H)$. Since this requires removing at least one edge from each of the $t$ copies, at least $t$ edges must be removed in total. 
Since $H'$ has at most $t(8+h)\cc(H)$ edges, this implies that one must remove at least a
\[
\frac{t}{t(8+h)\cc(H)} = \frac{1}{(8+h)\cc(H)} = \epsilon_0
\]
fraction of the edges. Consequently, for every $\epsilon < \epsilon_0$, the graph $H'$ is a \no-instance.

Finally, consider any vertex $u\in V(H')$. If its radius-$t$ view is entirely contained within some $H_i'$, then it coincides with the radius-$t$ view of the corresponding vertex $v\in V(H_i')$ in the \yes-instance $H_i'$. Otherwise, the radius-$t$ view of $u$ must be identical to the radius-$t$ neighborhood of the central vertex of $\hat{P}_{2t+1}$, which also appears in every $H_i'$. Thus, in all cases, the radius-$t$ view of $u$ matches that of some vertex in a \yes-instance.
\end{proof}

\section{Efficient algorithm via absence of hardness witness}\label{sec: efficient}
In this section, we prove that if $\Pcal$ does not admit any hardness witness, then $\Pcal$ can be tested efficiently.
\thmEfficient*

The lemma below follows from the definition of a hardness witness by taking the contrapositive.

\begin{lemma}[Consequence of the absence of hardness witnesses]\label{lem:hardwitabs}
If $\Pcal$ does not admit any hardness witness, then there exists a constant $\tau \in \Zbb_{>0}$ such that for every $H \in \Lcal(\Pcal)$ with $\cc(H) \ge 2$, there exists a connected component $K$ of $H$ such that for every $t \ge \tau$ and every $K' \in X(K)^t$, the graph $K'$ is not $\Lcal(\Pcal)$-minor-free.
\end{lemma}

\begin{proof}
Fix $H \in \Lcal(\Pcal)$ with $\cc(H) \ge 2$. Since $H$ is not a hardness witness, it follows from the definition that there exist a constant $\tau_H \in \Zbb_{>0}$ and a connected component $K$ of $H$ such that for every $K' \in X(K)^{\tau_H}$, the graph $K'$ is not $\Lcal(\Pcal)$-minor-free.

The same conclusion holds for every $t \ge \tau_H$, since every graph in $X(K)^t$ contains a graph in $X(K)^{\tau_H}$ as a subgraph, and $\Lcal(\Pcal)$-minor-freeness is closed under taking subgraphs.

The lemma follows by setting $\tau = \max_{H \in \Lcal(\Pcal)} \tau_H$.
\end{proof}


In fact, we will show in~\Cref{sec:decidable} that $\tau$ is a computable constant depending only on the property $\Pcal$. We now explain how \Cref{lem:hardwitabs} is used in our algorithm.

Suppose that $\Pcal$ does not admit any hardness witness, and let $H$ be a forbidden minor. We first consider the case where $H$ is connected. Consider a clustering obtained from an $(\epsilon,\delta)$-decomposition, and partition the clusters into \emph{groups}, each consisting of a constant number of clusters, where the constant depends only on $\epsilon$ and $\Delta$. If the input graph $G$ is far from being $H$-minor-free, then a constant fraction of the clusters must contain $H$ as a minor. By an averaging argument, there exists a group in which a constant fraction of the clusters contain $H$ as a minor. Since each group has constant size, $H$ can then be detected locally within that group.

We now turn to the case where $\cc(H)\ge2$. If $G$ is far from being $H$-minor-free, then for every connected component $K$ of $H$, a constant fraction of the clusters must contain $K$ as a minor. Again, by averaging, there exists a group in which a constant fraction of the clusters contain $K$ as a minor. By choosing the group size sufficiently large, we ensure that within such a group, the number of clusters containing $K$ as a minor is at least exponential in $\tau$. 
These clusters can then be concatenated into a long string via connecting paths. By \Cref{lem:hardwitabs}, there exists a connected component $K$ of $H$ such that every sufficiently long string of copies of $K$ contains a forbidden minor. Consequently, this forbidden minor can be detected locally within a single group.

\paragraph{Notation.} In the following discussion, for each $r\in\mathbb{Z}_{>0}$, for each $v\in V(G)$, we denote by $N^r(v)$ the \emph{subgraph} of $G$ induced by the vertex set $\{u\in V:\dist(u,v)\le r\}$. 

\subsection{An efficient algorithm}\label{sec: efficient-alg}

The algorithm of \Cref{thm: efficient} consists of two steps. The \underline{first step} is to \emph{locally verify} that the graph admits a good low-diameter decomposition, which is guaranteed if the graph excludes a forbidden minor. This can be done in $O\left(\frac{\log n}{\epsilon}\right) + O_{\epsilon,\Delta}(1)$ rounds using the $\left(\epsilon, O(\frac{1}{\epsilon})\right)$-decomposition with error detection described in~\Cref{lem: lowdiam-decomp}.

As discussed in \Cref{sec:previous-minor}, while the $\left(\epsilon, O(\frac{1}{\epsilon})\right)$-decomposition can be computed very efficiently in $O\left(\frac{\log^\ast n}{\epsilon}\right) + O_{\epsilon,\Delta}(1)$ rounds in networks excluding a forbidden minor, the $O\left(\frac{\log n}{\epsilon}\right)$ term arises from the error detection step: when the algorithm fails to produce a correct low-diameter decomposition due to the presence of forbidden minors, some vertices output \textsf{reject}.

Provided that a desired low-diameter decomposition \emph{exists}, we show that testing $\Lcal(\Pcal)$-minor-freeness reduces to detecting each forbidden minor locally. Accordingly, the \underline{second step} is to verify that no forbidden minor appears within any radius-$O_{\epsilon,\Delta}(1)$ neighborhood.

\begin{restatable}[Locally extracting forbidden minors]{lemma}{lemmaA}\label{lem: efficient}
Let $\Pcal$ be a minor-closed property that does not admit any hardness witness. Let $\epsilon \in (0,1)$ be a proximity parameter. Let $\epsilon' = \frac{\epsilon}{2|\Lcal(\Pcal)|}$. Suppose the network is promised to admit an $(\epsilon',\delta)$-decomposition for some integer $\delta$. Then there exists a number $\rho = \Delta^{O(\delta)}$ such that if the input graph $G$ is $\epsilon$-far from satisfying $\Pcal$, then there exists a vertex $v$ for which $N^\rho(v)$ is not $\Lcal(\Pcal)$-minor-free.
\end{restatable}


The $O\left(\frac{\log n}{\epsilon}\right)$ term in the round complexity of the first step is \emph{necessary} when  $\Lcal(\Pcal)$ does not contain a forest, in view of the $\Omega\left(\frac{\log n}{\epsilon}\right)$ lower bound~\cite{Cha23,LMR21}.

In contrast, when $\Lcal(\Pcal)$ contains a forest, we show that an $(\epsilon,\delta)$-decomposition with $\delta = O\left(\frac{1}{\epsilon}\log\frac{1}{\epsilon}\right)$ is automatically guaranteed by the absence of a forbidden forest minor within the radius-$\delta$ neighborhood of every vertex. Consequently, the existence of a low-diameter decomposition can be verified locally in $O_{\epsilon,\Delta}(1)$ rounds. This allows us to skip the first step entirely, bypass the $\Omega\left(\frac{\log n}{\epsilon}\right)$ barrier, and achieve an overall round complexity of $O_{\epsilon,\Delta}(1)$.


\begin{restatable}[Absence of a local forest minor $\rightarrow$ low-diameter decomposition]{lemma}{lemmaB}\label{lem: low-diam-decomp-forest-free}
Let $T$ be a fixed forest. For any $\epsilon \in (0,1)$, there exists an integer $\delta = O_{\Delta}\left(\frac{1}{\epsilon}\log\frac{1}{\epsilon}\right)$, depending on $T$, such that the following holds. For any graph $G = (V,E)$, if $T \npreceq N^\delta(v)$ for every vertex $v \in V$, then $G$ admits an $(\epsilon,\delta)$-decomposition.
\end{restatable}

We defer the proof of \Cref{lem: efficient} to \Cref{sec: efficient-pf} and the proof of \Cref{lem: low-diam-decomp-forest-free} to \Cref{sec: constant-alg-proof}.

\paragraph{Parameters.}
We set the parameters for our algorithm as follows. Let $\tau$ be the threshold guaranteed by \Cref{lem:hardwitabs}. We define
\begin{align*}
\epsilon' &= \frac{\epsilon}{2|\Lcal(\Pcal)|},
&\qquad
\delta_1  &= O\left(\frac{1}{\epsilon'}\right), \\
\delta_2  &= O_{\Delta}\left(\frac{\log \frac{1}{\epsilon'}}{\epsilon'} \right),
&\qquad
\rho      &= \Delta^{O(\delta)}.
\end{align*}
Here $\delta_1$ and $\delta_2$ are the cluster diameter bounds guaranteed by \Cref{lem: lowdiam-decomp} and \Cref{lem: low-diam-decomp-forest-free}, respectively, and $\rho$ is the parameter from \Cref{lem: efficient}.

\paragraph{The algorithm.}
If $\Lcal(\Pcal)$ does not contain a forest, then each vertex executes \hyperlink{step1}{\textbf{Step 1}} followed by \hyperlink{step2}{\textbf{Step 2}} with $\delta = \delta_1$. If $\Lcal(\Pcal)$ contains a forest, then each vertex skips \hyperlink{step1}{\textbf{Step 1}} and executes only \hyperlink{step2}{\textbf{Step 2}} with $\delta = \delta_2$.

\begin{description}
   \item[\hypertarget{step1}{\textbf{Step 1.}}]
   Each vertex computes an $(\epsilon',\delta)$-decomposition with error detection using the algorithm described in \Cref{lem: lowdiam-decomp}. As stated in \Cref{lem: lowdiam-decomp}, this procedure ensures that either some vertex outputs {\reject}, certifying that the network is not $\Lcal(\Pcal)$-minor-free, or it returns a valid $(\epsilon',\delta)$-decomposition $\Ccal = \{V_1, \ldots, V_k\}$.

   \item[\hypertarget{step2}{\textbf{Step 2.}}]
   Each vertex $v$ collects the topology of its radius-$\rho$ neighborhood $N^\rho(v)$, and outputs {\accept} if and only if no forbidden graph in $\Lcal(\Pcal)$ appears as a minor in $N^\rho(v)$.
\end{description}




Given the algorithm, we now use~\Cref{lem: efficient} and~\Cref{lem: low-diam-decomp-forest-free} to prove~\Cref{thm: efficient}.

\begin{proof}[Proof of \Cref{thm: efficient}]
To establish correctness, we first consider the case where the desired low-diameter decomposition does not exist.

Suppose \hyperlink{step1}{\textbf{Step 1}} is executed. By~\Cref{lem: lowdiam-decomp}, if the network does not admit an $(\epsilon',\delta_1)$-decomposition, then it is not $\Lcal(\Pcal)$-minor-free, and some vertex outputs {\reject}.

Suppose \hyperlink{step1}{\textbf{Step 1}} is skipped, i.e., $\Lcal(\Pcal)$ contains a forest. By~\Cref{lem: low-diam-decomp-forest-free}, if the network does not admit an $(\epsilon',\delta_2)$-decomposition, then it is not $\Lcal(\Pcal)$-minor-free, and some vertex outputs {\reject} when executing \hyperlink{step2}{\textbf{Step 2}}.

Therefore, it suffices to consider the case where the network admits an $(\epsilon',\delta)$-decomposition for some integer $\delta$. In this case, property testing $\Pcal$ reduces to executing \hyperlink{step2}{\textbf{Step 2}}, i.e., checking for forbidden minors within radius-$\rho$ neighborhoods.

If $G$ is $\Lcal(\Pcal)$-minor-free, then every vertex outputs {\accept}, as there is no forbidden minor. If $G$ is $\epsilon$-far from satisfying $\Pcal$, then by~\Cref{lem: efficient}, there exists a vertex whose radius-$\rho$ neighborhood contains some $H \in \Lcal(\Pcal)$ as a minor. Hence, some vertex outputs {\reject}. Therefore, the algorithm is correct.

\paragraph{Complexity.}
All parameters $\tau, \epsilon', \delta_1, \delta_2$ depend only on $\epsilon$, $\Delta$, and $\Pcal$, and are independent of $n$.

In the first part of the algorithm, we compute an $(\epsilon',\delta)$-decomposition with error detection, which requires $O\left(\frac{\log n}{\epsilon} + \frac{1}{\epsilon^5}\left(\log^5 \Delta \log \frac{1}{\epsilon} + \log^6 \frac{1}{\epsilon}\right)\right)$ rounds by~\Cref{lem: lowdiam-decomp}.

In the second part, each vertex gathers information within its radius-$\rho = \Delta^{O(\delta)}$ neighborhood. This neighborhood contains at most $\Delta^{\Delta^{O(\delta)}}$ edges, and thus can be learned in $\Delta^{\Delta^{O(\delta)}}$ rounds in the $\CONGEST$ model.

For $\delta = \delta_1 = O\left(\frac{1}{\epsilon'}\right)$, we have $\Delta^{\Delta^{O(\delta)}} = e^{\Delta^{O\left(\frac{1}{\epsilon}\right)}}$. For $\delta = \delta_2 = O_{\Delta}\left(\frac{\log \frac{1}{\epsilon'}}{\epsilon'}\right)$, we have $\Delta^{\Delta^{O(\delta)}} = e^{e^{O_{\Delta}\left(\frac{\log \frac{1}{\epsilon}}{\epsilon}\right)}}$.
Putting everything together, the overall round complexity is $O\left(\frac{\log n}{\epsilon}\right) + e^{\Delta^{O\left(\frac{1}{\epsilon}\right)}}$ when $\Lcal(\Pcal)$ does not contain a forest, and $e^{e^{O_{\Delta}\left(\frac{\log \frac{1}{\epsilon}}{\epsilon}\right)}}$ when $\Lcal(\Pcal)$ contains a forest.
\end{proof}




\subsection{Locally extracting forbidden minors}\label{sec: efficient-pf}
In this section, we prove~\Cref{lem: efficient} by implicitly grouping clusters using a ruling set on the cluster graph. Our algorithm only relies on the existence of such a ruling set and does not compute it explicitly.

\paragraph{Ruling set.}
An $(\alpha,\beta)$-\emph{ruling set} of a graph $G=(V,E)$ is a subset of vertices $S \subseteq V$ satisfying the following conditions:
\begin{description}
    \item[($\alpha$-independence)] For all distinct $u,v \in S$, $\dist(u,v) \ge \alpha$.
    \item[($\beta$-dominance)] For every vertex $v \in V$, there exists $s \in S$ such that $\dist(v,s) \le \beta$.
\end{description}

\paragraph{Grouping.}
Given an input graph $G$ and an $(\epsilon',\delta)$-decomposition $\Ccal$ as in~\Cref{lem: efficient}, let $G_\Ccal = G/\Ccal$ denote the cluster graph with vertex set $\Ccal$.  

For each integer $\alpha \in \mathbb{Z}_{>0}$, let $R_\alpha \subseteq \Ccal$ be an arbitrary $(2\alpha+1,2\alpha)$-ruling set of $G_\Ccal$. Such a ruling set exists, for example, by computing a maximal independent set in the power graph $G_\Ccal^{2\alpha}$.

For each cluster $S \in \Ccal$, define its identifier as
$\ID(S)=\max_{v\in S}\ID(v)$.
We partition $\Ccal$ into groups as follows.
Each cluster $S \in R_\alpha$ initiates a group and serves as its center.
Every cluster $S \in \Ccal$ is then assigned to the group whose center
in $R_\alpha$ is closest to $S$ in the cluster graph
$G_\Ccal = G/\Ccal$, breaking ties
in favor of the center with the largest identifier.
Let $\Ucal$ denote the resulting collection of groups.
We refer to $\Ucal$ as an $\alpha$-\emph{grouping} with respect to $\Ccal$.

Given an $\alpha$-grouping $\Ucal$ and a group $U \in \Ucal$, we slightly abuse notation and write
\[
G[U] = G\!\left[\bigcup_{S \in U} S\right]
\]
for the subgraph of the original graph $G$ induced by the union of clusters in $U$, and
\[
G_\Ccal[U] 
\]
for the subgraph of the cluster graph $G_\Ccal = G/\Ccal$ induced by $U$.

We have the following observation.

\begin{observation}[{Properties of $G[U]$}]\label{obs: grouping}
For every group $U$ in an $\alpha$-grouping $\Ucal$, the following hold.
\begin{itemize}
    \item $G[U]$ has diameter $O(\delta \alpha)$.
    \item {If $|\Ucal|\ge 2$, then $U$ contains at least $\alpha+1$ clusters, and $G[U]$ contains at least $\alpha$ inter-cluster edges of the clustering $\Ccal$.}
\end{itemize}
\end{observation}

\begin{proof}
Let $S \in R_\alpha$ be the center of group $U$. By $2\alpha$-dominance, every cluster in $U$ is within distance $2\alpha$ of $S$ in $G_\Ccal$. The tie-breaking rule ensures that every shortest path from such a cluster to $S$ stays within $U$. Since each cluster has diameter at most $\delta$, it follows that $G[U]$ has diameter $O(\delta\alpha)$.

The $(2\alpha+1)$-independence of $R_\alpha$ implies that all clusters within distance $\alpha$ of $S$ belong to $U$. If $|\Ucal|\ge 2$, a shortest path from $S$ to another center has length at least $2\alpha+1$. Its first $\alpha+1$ clusters belong to $U$, giving at least $\alpha$ inter-cluster edges in $G[U]$.
\end{proof}

\paragraph{Robustness of a group.}  Let $K$ be a connected graph. We say that a group $U \in \Ucal$ is \emph{$(\mu,K)$-robust} if it is not possible to remove fewer than $\mu$ edges from $G[U] \setminus E^r$ to make the resulting graph $K$-minor-free, where $E^r$ denotes the set of inter-cluster edges in the $(\epsilon',\delta)$-decomposition $\Ccal$.

Intuitively, if a group contains $\alpha$ inter-cluster edges, then we can afford to remove an additional $\alpha$ edges within that group while keeping the total number of removed edges within a constant factor of $|E^r|$. For a group to be useful in extracting a forbidden minor, it should be $(\alpha,K)$-robust for some connected component $K$ of some $H \in \Lcal(\Pcal)$; otherwise, we may simply remove $\alpha$ edges and discard the group.

{When $|\Ucal|\ge 2$, any $(\alpha,K)$-robust group $U$ contains $\Omega_{\epsilon,\Delta}(\alpha)$ clusters in which $K$ appears as a minor. For $|V(K)|\ge 2$, this follows because each cluster contains only $O_{\epsilon,\Delta}(1)$ edges; for $K=K_1$, it follows from \Cref{obs: grouping}.} Setting $\alpha$ to be exponential in $\tau$ guarantees that there exists $K'\in X(K)^\tau$ that appears as a minor in $G[U]$.

Specifically, given an input graph $G$ and an $(\epsilon',\delta)$-decomposition $\Ccal$ assumed in~\Cref{lem: efficient}, we have the following lemma, where $\tau$ is the constant given in~\Cref{lem:hardwitabs}.


\begin{restatable}[String of $K$-minors in an $(\alpha,K)$-robust group]{lemma}{KeyObs}\label{lem: key-obs}
Let $\Ucal$ be an $\alpha$-grouping with respect to $\Ccal$. There exists a choice of $\alpha = \Delta^{O(\delta)}$ such that for any connected graph $K$, if {$|\Ucal|\ge 2$ and} a group $U \in \Ucal$ is $(\alpha,K)$-robust, then there exists a graph $K' \in X(K)^\tau$ that appears as a minor of $G[U]$.
\end{restatable}


We prove \Cref{lem: efficient} using \Cref{lem: key-obs}.

\lemmaA*

\begin{proof}
We set $\alpha = \Delta^{O(\delta)}$ according to \Cref{lem: key-obs}.
We set $\rho$ to be the maximum diameter of any group, which is \[\rho =O(\delta\alpha)=\Delta^{O(\delta)}\] by~\Cref{obs: grouping}.
Let $E^r$ denote the set of inter-cluster edges in the $(\epsilon',\delta)$-decomposition $\Ccal$, and consider an $\alpha$-grouping $\Ucal$. 
{If $|\Ucal|=1$, then $G$ itself has diameter at most $\rho$, so $N^\rho(v)=G$ for every vertex $v$, and the claim is immediate. Hence, we may assume that $|\Ucal|\ge 2$.}

If $G$ is $\epsilon$-far from satisfying $\Pcal$, then by a pigeonhole argument there exists some $H \in \Lcal(\Pcal)$ such that $G$ is $\frac{\epsilon}{|\Lcal(\Pcal)|}$-far from being $H$-minor-free. Otherwise, one could remove a $\frac{\epsilon}{|\Lcal(\Pcal)|}$-fraction of edges for each forbidden minor to make $G$ $\Lcal(\Pcal)$-minor-free.

Fix any connected component $K$ of $H$. We claim that there exists a group $W \in \Ucal$ that is $(\alpha,K)$-robust. The reason is as follows. For each group $U \in \Ucal$, define $E^r(U) = E(G[U]) \cap E^r$ to be the set of inter-cluster edges contained in $G[U]$. By~\Cref{obs: grouping}, we have $|E^r(U)| \ge \alpha$. 
If no group in $\Ucal$ is $(\alpha,K)$-robust, then we could remove at most $\alpha$ additional edges for every group to eliminate all $K$-minors within it. 
Consequently, the total number of removed edges would be
\[
|E^r| + |\Ucal|\cdot \alpha \;\le\; |E^r| + \sum_{U \in \Ucal} |E^r(U)| \;\le\; 2|E^r|.
\]
The fraction of edges removed is at most $\frac{2|E^r|}{|E|} \le 2\epsilon' = \frac{\epsilon}{|\Lcal(\Pcal)|}$, contradicting the choice of $H$.


If $\cc(H)=1$, then the above argument implies that $G[W]$ is $(\alpha,H)$-robust, and in particular $H \preceq G[W]$. Otherwise, let $K$ be the connected component of $H$ guaranteed by~\Cref{lem:hardwitabs}. Applying~\Cref{lem: key-obs} with $U=W$ and this component $K$, we obtain a graph $K' \in X(K)^\tau$ such that $K'$ is a minor of $G[W]$. By the choice of $K$, the graph $K'$ is not $\Lcal(\Pcal)$-minor-free, and hence $G[W]$ is not $\Lcal(\Pcal)$-minor-free.

Finally, since $G[W]$ has diameter at most $\rho$, it is contained within the radius-$\rho$ neighborhood of some vertex $v \in V(G)$. Therefore, vertex $v$ detects a forbidden minor in $N^\rho(v)$ and outputs {\reject}.
\end{proof}

To prove~\Cref{lem: key-obs}, we rely on a helper lemma.
For every  $d\in\Zbb_{>0}$ and $j\in\mathbb{Z}_{>0}$, we define 
\[B_{d}(j)=\begin{cases}
    1+d\cdot B_d(j-1), & j\ge 2,\\
    1, & j=1.
\end{cases}\]


For any vertex $u$ in a rooted tree $T$, we write $T_u$ to denote the subtree of $T$ rooted at $u$.

\begin{lemma}[Heavy path extraction]\label{lem: tech-lem-2}
Let $T$ be a rooted tree with maximum degree at most $d$. Each vertex is labeled either $0$ or $1$; we refer to vertices labeled $0$ and those labeled $1$ as $0$-vertices and $1$-vertices, respectively. For a vertex $v \in T$, we call $v$ a $\star$-vertex if \underline{at least one} of the following holds.
\begin{itemize}
    \item $v$ is a $1$-vertex.
    \item $v$ has two children $u_1$ and $u_2$, with $T_{u_i}$ containing a $1$-vertex for each $i\in\{1,2\}$.
\end{itemize}
For every positive integer $z$, if $T$ contains at least $B_d(z)$ $1$-vertices, there exists a root-to-leaf path $P$ that contains at least $z$ $\star$-vertices.
\end{lemma}

\begin{proof}
For $z=1$, any root-to-leaf path through a $1$-vertex suffices, so assume $z\ge 2$.
We prove the statement by induction on $|V(T)|$. The base case $|V(T)|=1$ is immediate.
Assume the claim holds for all trees with at most $n$ vertices. Let $T$ be a tree with $n+1$ vertices, and suppose it contains at least $B_d(z)$ $1$-vertices. We distinguish two cases depending on whether the root $r$ is a $\star$-vertex.

\paragraph{Case 1: $r$ is not a $\star$-vertex.}
In this case, there is at most one child $u$ of $r$ such that the subtree $T_u$ contains a $1$-vertex. Since all $1$-vertices lie in $T_u$, the subtree $T_u$ contains at least $B_d(z)$ $1$-vertices and has at most $n$ vertices. By the induction hypothesis, there exists a root-to-leaf path $P'$ in $T_u$ containing at least $z$ $\star$-vertices. Extending $P'$ by adding $r$ yields a root-to-leaf path $P$ in $T$ with at least $z$ $\star$-vertices.

\paragraph{Case 2: $r$ is a $\star$-vertex.}
Let $u$ be a child of $r$ such that $T_u$ contains the maximum number of $1$-vertices among all children of $r$, breaking ties arbitrarily. By averaging, the subtree $T_u$ contains at least
$\frac{B_d(z)-1}{d} = B_d(z-1)$ 
$1$-vertices. Since $|V(T_u)| \le n$, the induction hypothesis implies that $T_u$ contains a root-to-leaf path $P'$ with at least $(z-1)$ $\star$-vertices. Extending $P'$ by adding $r$ gives a root-to-leaf path $P$ in $T$ with at least $z$ $\star$-vertices.
\end{proof}

We are now ready to prove \Cref{lem: key-obs}. 


\KeyObs*

\begin{proof}
We set 
\[
\alpha \;=\; \Delta^{\delta+1}\cdot B_{\Delta^{\delta+1}}(\tau) \;=\; \Delta^{O(\delta)},
\]
and show that this choice suffices.
{If $\tau=1$, robustness implies that $K\preceq G[U]\setminus E^r$, which proves the claim. Hence, assume that $\tau\ge 2$.}

\paragraph{Many clusters in $U$ contain a $K$-minor.} We first claim that $U$ contains at least $B_{\Delta^{\delta+1}}(\tau)$ clusters in which $K$ appears as a minor. {If $K=K_1$, every cluster contains a $K$-minor, and \Cref{obs: grouping} gives $|U|\ge\alpha+1\ge B_{\Delta^{\delta+1}}(\tau)$. Thus, assume $|V(K)|\ge 2$.} Since each cluster has diameter at most $\delta$, the number of edges inside any cluster is at most $\Delta^{\delta+1}$. If fewer than $B_{\Delta^{\delta+1}}(\tau)$ clusters contain a $K$-minor, then removing all edges inside these clusters deletes {fewer than}
$\Delta^{\delta+1}\cdot B_{\Delta^{\delta+1}}(\tau)=\alpha$
edges. This would make {$G[U]\setminus E^r$} $K$-minor-free, contradicting the assumption that $U$ is $(\alpha,K)$-robust.

\paragraph{A partition of $U$.} We now work with the induced subgraph $G_\Ccal[U]$ of the cluster graph $G_\Ccal = G / \Ccal$, where each cluster is labeled $1$ if it contains a $K$-minor and $0$ otherwise. By the above argument, there are at least $B_{\Delta^{\delta+1}}(\tau)$ clusters labeled $1$.

Let $T$ be an arbitrary rooted spanning tree of $G_\Ccal[U]$, and define $\star$-vertices as in~\Cref{lem: tech-lem-2}. Since each cluster has diameter at most $\delta$, the maximum degree of $G_\Ccal[U]$ is upper bounded by $\Delta^{\delta+1}$. Applying~\Cref{lem: tech-lem-2} with $d=\Delta^{\delta+1}$ yields a root-to-leaf path $P$ of $T$ that contains at least $\tau$ $\star$-vertices. Let $Q_1,\ldots,Q_\tau$ denote these $\star$-vertices in order along $P$ from the root to the leaf.

    We partition $U=U_1 \cup \cdots \cup U_\tau$ according to this path, as follows. Let $T_{Q_i}$ be the subtree of $T$ rooted at $Q_i$. Define
\[
U_1 = V(T) \setminus V(T_{Q_2}), \quad
U_\tau = V(T_{Q_\tau}), \quad \text{and} \quad
U_i = V(T_{Q_i}) \setminus V(T_{Q_{i+1}}) \;\; \text{for } 2 \le i \le \tau-1.
\]
By the definition of $\star$-vertices, each $U_i$ contains at least one cluster labeled $1$, so $G[U_i]$ contains a $K$-minor.
According to \Cref{lem: prel-md}, there exists a $K$-{\md} of $G[U_i]$, denoted as $(\Kcal_i,\pi_i)$, such that $V(K)$ is mapped to $\Kcal_i$ under $\pi_i$ in a bijective manner. 

\paragraph{Concatenating the minors.} We claim that combining the $K$-{\md} of $G[U_i]$ for all $i \in [\tau]$ yields a $K'$-{\md} of $G[U]$ for some $K' \in X(K)^\tau$. In particular, this implies that $K'$ appears as a minor of $G[U]$, as required.

The idea is that, by construction, for every $i \in [\tau-1]$, there is an edge $e_i=\{u_i,v_{i+1}\}$ in $G$ between a vertex $u_i$ in $G[U_i]$ and a vertex $v_{i+1}$ in $G[U_{i+1}]$. These edges allow us to concatenate the $K$-minors.

Formally, we construct $K' \in X(K)^\tau$ as follows. Let $K_1, \ldots, K_\tau$ be $\tau$ copies of $K$. For each $i \in [\tau-1]$, we choose $\port_2(K_i)$ to be the vertex whose role is played by $u_i$, and $\port_1(K_{i+1})$ to be the vertex whose role is played by $v_{i+1}$. The choices of $\port_1(K_1)$ and $\port_2(K_\tau)$ can be made arbitrarily.
\end{proof}

    
    



\subsection{Low-diameter decomposition via absence of a local forest minor}\label{sec: constant-alg-proof}

In this section, we prove~\Cref{lem: low-diam-decomp-forest-free}.

Let $k \ge 0$. A graph class $\Gcal$ is \emph{$k$-growth-bounded}~\cite{Cha23a} if there exists a function $C(\Gcal,\Delta) > 0$, depending only on $\Delta$ and $\Gcal$, such that for every $d \in \mathbb{Z}_{>0}$, every $G \in \Gcal$, and every vertex $v \in V(G)$,
\[
|\{u \in V(G) : \dist(v,u) \le d\}| \le C(\Gcal,\Delta)\cdot d^k.
\]
In other words, for every vertex in every graph in $\Gcal$, its radius-$d$ neighborhood has size $O_{\Delta}(d^k)$. 

We emphasize that $\Delta$ denotes the maximum degree of the graph $G$, not a degree bound that holds for all graphs in the class $\Gcal$; in particular, $\Gcal$ does not have to consist of bounded-degree graphs.

Let $\Gcal_{\pw \le k}$ denote the class of graphs with pathwidth at most $k$.

\begin{lemma}[Bounded pathwidth $\rightarrow$ bounded growth~{\cite{Cha23a}}]\label{lem: poly-growth}
    $\Gcal_{\pw \le k}$ is $k$-growth-bounded.
\end{lemma}

Intuitively, if the radius-$\delta$ neighborhood of a vertex $v$ exhibits sub-exponential growth, then one can obtain a low-diameter decomposition as follows: as we explore the neighborhood of $v$ layer by layer, we encounter a thin boundary that separates $v$ from the rest of the graph. Repeating this process ensures that no connected component of large diameter remains.

We emphasize that $G$ does not need to come from the graph class $\Gcal$ in the following lemma.

\begin{lemma}[Local growth-bounded neighborhoods $\rightarrow$ low-diameter decomposition]\label{lem: low-diam-decomp-bdd-growth}
    Let $\Gcal$ be any $k$-growth-bounded graph class that is closed under taking subgraphs. For any $\epsilon \in (0,1)$, there exists an integer $\delta = O_\Delta\!\left(\frac{1}{\epsilon}\log\frac{1}{\epsilon}\right)$, where the hidden constant depends only on $\Delta$, $k$, and $\Gcal$, such that the following holds. For any graph $G=(V,E)$, if for every vertex $v \in V$ we have $N^\delta(v) \in \Gcal$, then $G$ admits an $(\epsilon,\delta)$-decomposition.
\end{lemma}

\begin{proof}
For each vertex $v \in V$ and each $i \in \mathbb{Z}_{>0}$, let $E^i(v)$ be the set of edges in $N^i(v)$, and let $E_b^i(v) = E^i(v) \setminus E^{i-1}(v)$.

We claim that if $\delta$ satisfies
\begin{equation}\label{eq: bdd-growth}
    \frac{2(1+\epsilon)^{\delta-1}}{\Delta} \ge C(\Gcal,\Delta)\cdot \delta^k,
\end{equation}
then there exists some $2 \le j \le \delta$ such that $|E_b^j(v)| \le \epsilon |E^{j-1}(v)|$.

If the claim is not true, then for every $2 \le i \le \delta$, we have $|E_b^i(v)| > \epsilon |E^{i-1}(v)|$, which implies
\begin{align*}
|E^i(v)|
&= |E^{i-1}(v)| + |E_b^i(v)| \\
&> (1+\epsilon)\,|E^{i-1}(v)| \\
&\ge (1+\epsilon)^{i-1}\,|E^1(v)| \\
&\ge (1+\epsilon)^{i-1}.
\end{align*}
Thus,
\begin{align*}
|V(N^\delta(v))|
&\ge \frac{2|E^\delta(v)|}{\Delta} 
&& \text{(each vertex has degree at most $\Delta$)} \\
&> \frac{2(1+\epsilon)^{\delta-1}}{\Delta}
&& \text{(by the above bound)} \\
&\ge C(\Gcal,\Delta)\cdot \delta^k
&& \text{(by \Cref{eq: bdd-growth})},
\end{align*}
which contradicts the assumption that $\Gcal$ is $k$-growth-bounded and that $N^\delta(v) \in \Gcal$.

Setting $\delta = O_\Delta\!\left(\frac{1}{\epsilon}\log\frac{1}{\epsilon}\right)$ suffices to satisfy~\Cref{eq: bdd-growth}.

\paragraph{Carving procedure.}
Fix such a $\delta$. We perform the following iterative carving procedure: whenever there exists a connected component $U$ in the remaining graph with diameter greater than $2\delta$, we pick an arbitrary vertex $u \in U$, find some $j \le \delta$ such that $|E_b^j(u)| \le \epsilon |E^{j-1}(u)|$ (which exists by the above argument, since $\Gcal$ is closed under taking subgraphs), and remove the edges $E_b^j(u)$.

Let $E^r$ be the set of all edges removed during this process. It remains to bound $|E^r|$. Each removal of $E_b^j(u)$ creates a new connected component induced by $E^{j-1}(u)$ containing $u$. This component has diameter at most $2\delta$, and therefore will not be modified in subsequent iterations. 

We charge the removed edges $E_b^j(u)$ to $E^{j-1}(u)$. Since $|E_b^j(u)| \le \epsilon |E^{j-1}(u)|$, each such component is charged at most an $\epsilon$-fraction of its edges. As these components are disjoint, the total number of removed edges satisfies $|E^r| \le \epsilon |E|$.

Therefore, the carving procedure yields an $(\epsilon,2\delta)$-decomposition. The proof is completed by setting $\delta' = 2\delta$.
\end{proof}

\begin{lemma}[{Excluding forest theorem~\cite{RS83}}]\label{lem: RS-forest-free}
    For every forest $T$, there exists an integer $k$ such that every $T$-minor-free graph has pathwidth at most $k$.
\end{lemma}

We are now ready to prove~\Cref{lem: low-diam-decomp-forest-free}.

\lemmaB*

\begin{proof} 
Apply~\Cref{lem: RS-forest-free} to the forest $T$. Then there exists an integer $k$ such that every $T$-minor-free graph belongs to $\Gcal_{\pw \le k}$. By~\Cref{lem: poly-growth}, the class $\Gcal_{\pw \le k}$ is $k$-growth-bounded.

Applying~\Cref{lem: low-diam-decomp-bdd-growth} with this parameter $k$, we obtain an integer $\delta = O_\Delta\!\left(\frac{1}{\epsilon}\log\frac{1}{\epsilon}\right)$.

Now let $G$ be any graph such that $N^\delta(v)$ is $T$-minor-free for every $v \in V(G)$. Then $N^\delta(v) \in \Gcal_{\pw \le k}$ for every $v \in V(G)$, and hence the conditions of~\Cref{lem: low-diam-decomp-bdd-growth} are satisfied. It follows that $G$ admits an $(\epsilon,\delta)$-decomposition, as required.
\end{proof}

\section{Decidability}\label{sec:decidable}
In this section, we prove \Cref{thm:decidable}. As a consequence, given a list of forbidden minors $\Lcal$, it is decidable which of the following complexity classes applies to property testing of the minor-closed property $\Pcal$ defined by $\Lcal$: $O_{\epsilon,\Delta}(1)$, $\Theta_{\epsilon,\Delta}(\log n)$, or $\Theta_{\epsilon,\Delta}(D)$.

\decidable*

We first recall the definition of a hardness witness $H\in \Lcal$:
\begin{itemize}
    \item $\cc(H) \geq 2$.
    \item For every integer $t \in \Zbb_{>0}$ and every connected component $R$ of $H$, there exists an $\Lcal$-minor-free graph in $X(R)^t$.
\end{itemize}

In the following discussion, for any alphabet $A$, we write $A^\ast$ to denote the set of all finite strings over $A$.
The main idea of the proof is to view a \emph{bipolar graph} in $X(R)^t$ as a \emph{string} of length $t$ over the alphabet $X(R)$. Given a graph $H \in \mathcal{L}$, we show that, to verify the second condition in the definition of a hardness witness, it suffices to examine all bipolar graphs $s \in X(R)^t$ for \emph{one} specific large length $t$.

To establish this, we first show that for any connected graph $R$, the set of $\mathcal{L}$-minor-free graphs in $X(R)^*$ forms a regular language. We then apply the pumping lemma to conclude that if there exists a sufficiently long accepting instance, then we can generate accepting instances of arbitrary length.

\paragraph{Rooted subgraphs.}
Let \(K\) be an induced subgraph of \(H\), and let \(v \in V(K)\). We say that \((K,v)\) is a \emph{rooted subgraph} of \(H\) if for every edge \(e = \{u,w\} \in E(H)\) with \(u \in V(K)\) and \(w \in V(H) \setminus V(K)\), it holds that \(u = v\). We do not require such an edge \(e\) to exist.

Intuitively, a rooted subgraph is a subgraph \(K\) together with a distinguished vertex \(v\) such that any edge leaving \(K\) must be incident to \(v\); that is, all connections from \(K\) to the rest of \(H\) pass through \(v\).

For example, if \(K\) is a connected component of \(H\), then \((K,v)\) is a rooted subgraph of \(H\) for every \(v \in V(K)\). As another example, if \(H\) is a cycle, then every non-trivial rooted subgraph \((K,v)\) where $K$ is not a singleton must satisfy \(K = H\), in which case \(v\) can be any vertex of \(H\).


\begin{lemma}[Regularity of $\Acal_{R,H}$]\label{lem:regular-language}
Let $H$ be any graph and $R$ be a connected graph. Then
\[
\Acal_{R,H} = \{s \in X(R)^\ast : s \text{ is $H$-minor-free}\}
\]
is a regular language over the alphabet $X(R)$. 

Moreover, there exists a deterministic finite automaton (DFA) $\Mcal_{R,H}$ recognizing $\Acal_{R,H}$ with $2^{c_H}+1$ states, where $c_H$ denotes the number of rooted subgraphs of $H$.
\end{lemma}

\subsection{Proof of decidability}

Before proving \Cref{lem:regular-language}, we use it to establish \Cref{thm:decidable}.  
Let $R$ be a connected graph and let $\Lcal$ be a collection of forbidden minors. Consider the language
\[
\Acal_{R,\Lcal}
= \{s \in X(R)^* : s \text{ is $\Lcal$-minor-free}\}
= \bigcap_{H \in \Lcal} \Acal_{R,H}.
\]

It is well known that the class of regular languages is closed under finite intersection. In particular, if each language $\Acal_i$ is recognized by a DFA with $\ell_i$ states, then $\bigcap_i \Acal_i$ is recognized by a DFA with $\prod_i \ell_i$ states. Applying this fact, we obtain a DFA $\Mcal_{R,\Lcal}$ recognizing $\Acal_{R,\Lcal}$ with
\[
\prod_{H \in \Lcal} \left(2^{c_H}+1\right)
\]
states.

\begin{claim}[Pumping lemma]\label{claim:pumping}
Let $\tau = \prod_{H \in \Lcal}  \left(2^{c_H}+1\right)$. The following two statements are equivalent:
\begin{enumerate}
    \item There exists $G' \in X(R)^\tau$ such that $G'$ is $\Lcal$-minor-free. \label{ii-1}
    \item For every $t \in \Zbb_{>0}$, there exists $G' \in X(R)^t$ such that $G'$ is $\Lcal$-minor-free. \label{ii-2}
\end{enumerate}
\end{claim}

\begin{proof}
Applying the pumping lemma to the DFA $\Mcal_{R,\Lcal}$, every string $s \in \Acal_{R,\Lcal}$ of length at least $\tau$ can be written as $s = xyz$ such that $|y| \ge 1$, $|xy| \le \tau$, and $xy^i z \in \Acal_{R,\Lcal}$ for all $i \in \Zbb_{\ge 0}$.

It suffices to show that \Cref{ii-1} implies \Cref{ii-2}. Suppose \Cref{ii-1} holds. Then there exists a string $s \in \Acal_{R,\Lcal}$ of length $\tau$. By the pumping lemma, for any $t \in \Zbb_{>0}$, we can obtain a string $s' \in \Acal_{R,\Lcal}$ of length \underline{at least} $t$ by pumping.

Viewing $s' \in X(R)^*$ as a bipolar graph, it is $\Lcal$-minor-free. Since $\Lcal$-minor-freeness is preserved under taking subgraphs, the prefix of $s'$ of length $t$ is also $\Lcal$-minor-free and belongs to $X(R)^t$. This proves \Cref{ii-2}.
\end{proof}

\begin{proof}[Proof of \Cref{thm:decidable}]
A graph $H \in \Lcal$ is a hardness witness for $\Lcal$ if $\cc(H) \ge 2$ and, for every connected component $R$ of $H$ and every integer $t \in \Zbb_{>0}$, there exists an $\Lcal$-minor-free graph in $X(R)^t$.
By \Cref{claim:pumping}, the second condition is equivalent to requiring that for every connected component $R$ of $H$, there exists an $\Lcal$-minor-free graph in $X(R)^\tau$, where $\tau = \prod_{H' \in \Lcal}  \left(2^{c_{H'}}+1\right)$ is computable from $\Lcal$.
Therefore, it is decidable whether a given finite list of forbidden minors $\Lcal$ admits a hardness witness: for each graph $H \in \Lcal$ with $\cc(H) \ge 2$, and for each connected component $R$ of $H$, we enumerate all bipolar graphs in $X(R)^\tau$ and check whether at least one is $\Lcal$-minor-free.
\end{proof}

\subsection{Regularity of $\Acal_{R,H}$}

In this section, we prove \Cref{lem:regular-language} by constructing a DFA $\Mcal_{R,H}$ that recognizes $\Acal_{R,H}$ with $2^{c_H}+1$ states, where $c_H$ denotes the number of rooted subgraphs of $H$.

\paragraph{Feasible rooted subgraphs.}
For any string $s \in X(R)^\ast$, we say that a rooted subgraph $(K,p)$ of $H$ is \emph{feasible} for $s$ if there exists a $K$-\md\ of $s$ in which $\port_2(s)$ plays the role of $p$. Recall that any string $s \in X(R)^\ast$ can be viewed as a bipolar graph with $\port_2(s)$ as its second port. We write $\Fcal(s)$ for the collection of all rooted subgraphs $(K,p)$ of $H$ that are feasible for $s$. For the special case where $s$ is the empty string, we set $\Fcal(s) = \bot$, where $\bot$ is a special symbol. 

Intuitively, $\Fcal(s)$ captures the information about $s$ relevant for determining $H$-minor-freeness of any extension of $s$. We construct a DFA whose states correspond to sets of rooted subgraphs of $H$, together with a special symbol $\bot$, such that the automaton maps each string $s$ to the state $\Fcal(s)$. We write $Q_H$ to denote the set of states. That is,
\[
Q_H \;=\; \{\bot\} \;\cup\; \left\{ \Fcal \subseteq \mathcal{T}(H) \right\},
\]
where $\mathcal{T}(H)$ is the set of all rooted subgraphs of $H$.




\begin{claim}[Restricting a $K$-\md\ to a prefix]
\label{claim:md-intersection}
Let $(K,p)$ be a rooted subgraph of $H$. Let $s$ be a non-empty prefix of a string $s_+ \in X(R)^\ast$, and let $\Ccal$ be a $K$-\md\ of $s_+$ in which $\port_2(s_+)$ plays the role of $p$. Let $\Ccal_\diamond$ be the restriction of $\Ccal$ to $s$. Then there exists a rooted subgraph $(K_\diamond,p_\diamond)$ of $H$ such that
$K_\diamond$ is an induced subgraph of $K$, and $\Ccal_\diamond$ is a $K_\diamond$-\md\ of $s$ in which
$\port_2(s)$ plays the role of $p_\diamond$.
\end{claim}

\begin{proof}
If $s=s_+$, the claim follows by taking $(K_\diamond,p_\diamond)=(K,p)$, so suppose that $s$ is a proper prefix of $s_+$.

Let $\pi:V(K)\to\Ccal$ be the bijection
associated with the $K$-\md\ $\Ccal$. Define $W\subseteq V(K)$ to be the set of vertices mapped to some clusters in $\Ccal$ that have non-empty intersection with $s$. Let $K_\diamond=K[W]$. Then restricting $\pi$ on $W$ gives a $K_\diamond$-\md\ on $s$. It remains to show that
$(K_\diamond,p_\diamond)$ is a rooted subgraph of $H$.

First, we claim that $K_\diamond$ is a rooted subgraph of $K$. By construction, $K_\diamond$ is an induced subgraph of $K$. Suppose, for contradiction, that there exists an edge in $K$ between a vertex in $V(K_\diamond) \setminus \{p_\diamond\}$ and a vertex in $V(K) \setminus V(K_\diamond)$. This implies the existence of an edge in $s_+$ between a vertex in $V(s) \setminus \{\port_2(s)\}$ and a vertex in $V(s_+) \setminus V(s)$, which is impossible. We next show that $K_\diamond$ is a rooted subgraph of $H$. Since $K$ is an induced subgraph of $H$, it follows that $K_\diamond$ is also an induced subgraph of $H$. Suppose that there exists an edge between a vertex in $V(K_\diamond) \setminus \{p_\diamond\}$ and a vertex in $V(H) \setminus V(K_\diamond)$. If the latter vertex belongs to $V(K) \setminus V(K_\diamond)$, this contradicts the fact that $K_\diamond$ is a rooted subgraph of $K$. Otherwise, it belongs to $V(H) \setminus V(K)$, contradicting the fact that $K$ is a rooted subgraph of $H$.
\end{proof}

\begin{claim}[Transition function]\label{clm:validity}
There exists a function $\gamma: Q_H \times X(R) \to Q_H$ such that for any string $s \in X(R)^\ast$ and any symbol $\alpha \in X(R)$,
\[
\Fcal(s\alpha) = \gamma(\Fcal(s), \alpha).
\]
\end{claim}

\begin{proof}
For the empty string $s$, we define $\gamma(\bot, \alpha) = \Fcal(\alpha)$. We now consider non-empty strings.

It suffices to show that if $s, s' \in X(R)^\ast$ satisfy $\Fcal(s) = \Fcal(s')$, then $\Fcal(s\alpha) = \Fcal(s'\alpha)$. By symmetry, it is enough to prove that if a rooted subgraph $(K,p)$ of $H$ is feasible for $s\alpha$, then it is also feasible for $s'\alpha$.

Let $\Ccal$ be a $K$-\md\ of $s\alpha$ in which $\port_2(s\alpha)$ plays the role of $p$. Let $\Ccal_\diamond$ be the restriction of $\Ccal$ to $s$. By \Cref{claim:md-intersection}, there exists a rooted subgraph $(K_\diamond,p_\diamond)$ of $H$ such that $K_\diamond \subseteq K$ and $\Ccal_\diamond$ is a $K_\diamond$-\md\ of $s$ in which $\port_2(s)$ plays the role of $p_\diamond$. Thus, $(K_\diamond,p_\diamond)$ is feasible for $s$.

Since $\Fcal(s) = \Fcal(s')$, $(K_\diamond,p_\diamond)$ is also feasible for $s'$. Let $\Ccal_\diamond'$ be a corresponding $K_\diamond$-\md\ of $s'$ in which $\port_2(s')$ plays the role of $p_\diamond$.

Replacing $\Ccal_\diamond$ with $\Ccal_\diamond'$ in $\Ccal$ yields a $K$-\md\ of $s'\alpha$ in which $\port_2(s'\alpha)$ plays the role of $p$. Therefore, $(K,p)$ is feasible for $s'\alpha$.
\end{proof}

\paragraph{The DFA $\Mcal_{R,H}$.}
We construct the DFA $\Mcal_{R,H}$ as follows.
\begin{itemize}
    \item The alphabet is $X(R)$.
    \item The set of states is
    $Q_H = \{\bot\} \;\cup\; \left\{ \Fcal \subseteq \mathcal{T}(H) \right\}$.
    \item The initial state is the special symbol $q_0 = \bot$.
    \item The transition function $\gamma: Q_H \times X(R) \to Q_H$ is given by \Cref{clm:validity}.
    \item The set of accepting states $F \subseteq Q_H$ is defined as follows: $q_0\in F$, and a state $q \in Q_H \setminus \{q_0\}$ belongs to $F$ if and only if $K \neq H$ for every rooted subgraph $(K,p) \in q$.
\end{itemize}

We are now ready to prove \Cref{lem:regular-language}.

\begin{proof}[Proof of~\Cref{lem:regular-language}]
By construction, $\Mcal_{R,H}$ has $2^{c_H} + 1$ states, where $c_H = |\mathcal{T}(H)|$ is the number of rooted subgraphs of $H$.

It remains to show that $\Mcal_{R,H}$ recognizes $\Acal_{R,H}$. That is, $\Mcal_{R,H}$ accepts a string $s$ if and only if $s$ is $H$-minor-free. By \Cref{clm:validity}, the automaton maps each string $s$ to the state $\Fcal(s)$. By the definition of the accepting states, $\Mcal_{R,H}$ accepts $s$ if and only if $K \neq H$ for every rooted subgraph $(K,p)$ feasible for $s$, which holds if and only if $s$ is $H$-minor-free.
\end{proof}

\section{Graphs on surfaces}\label{sec:surface}

In this section, we study the problem of testing graph embeddability on surfaces.  
Given a surface $\Sigma$, let $\Pcal_\Sigma$ denote the class of graphs that are embeddable on $\Sigma$. It is well known that $\Pcal_\Sigma$ is closed under taking minors. By applying our characterization as a black box, we show that $\Theta_{\epsilon,\Delta}(\log n)$ is the tight round complexity bound for testing $\Pcal_\Sigma$. We also present an alternative algorithm for testing $\Pcal_\Sigma$ that does not require explicit knowledge of the forbidden minors $\Lcal(\Pcal_\Sigma)$, obtained via a slight modification of our general algorithm.

We briefly review the necessary background on surfaces and graph embeddings; for a more comprehensive treatment, we refer the reader to the survey~\cite{archdeacon96} and the references therein.

\paragraph{Surfaces.} We focus on \emph{closed surfaces}, i.e., connected, compact Hausdorff topological spaces in which every point has a neighborhood homeomorphic to a two-dimensional open disk. For each $g \in \Zbb_{\ge 0}$, let $\Sigma_0(g)$ denote the surface obtained from the sphere by adding $g$ handles. For each $g \in \Zbb_{>0}$, let $\Sigma_1(g)$ denote the surface obtained from the sphere by adding $g$ crosscaps.

Up to homeomorphism, every closed surface is uniquely determined by its \emph{orientability} and \emph{genus}. Let $\Sbb_0(g)$ be the set of surfaces homeomorphic to $\Sigma_0(g)$; each $\Sigma \in \Sbb_0(g)$ is orientable and has genus $\gamma(\Sigma) = g$. Similarly, let $\Sbb_1(g)$ be the set of surfaces homeomorphic to $\Sigma_1(g)$; each $\Sigma \in \Sbb_1(g)$ is non-orientable and has non-orientable genus $\tilde{\gamma}(\Sigma) = g$. Every closed surface belongs to exactly one of these families.

For example, the sphere has orientable genus $0$, the torus has orientable genus $1$, and the double torus has orientable genus $2$. The real projective plane has non-orientable genus $1$, and the Klein bottle has non-orientable genus $2$.

The \emph{Euler genus} of a surface $\Sigma$ is defined by
\[
\eg(\Sigma) =
\begin{cases}
    2\gamma(\Sigma), & \text{if $\Sigma$ is orientable}, \\
    \tilde{\gamma}(\Sigma), & \text{if $\Sigma$ is non-orientable}.
\end{cases}
\]

\paragraph{Graph embeddings.} Let $G = (V,E)$ be a graph. An \emph{embedding} of $G$ on a surface $\Sigma$ is a mapping $\sigma$ that sends vertices to distinct points of $\Sigma$ and edges to simple curves on $\Sigma$ such that each edge $\{u,v\}$ is mapped to a curve connecting $\sigma(u)$ and $\sigma(v)$, and no two edges intersect except at shared endpoints.

 The \emph{genus} (respectively, \emph{non-orientable genus}) of $G$, denoted $\gamma(G)$ (respectively, $\tilde{\gamma}(G)$), is the smallest $k$ such that $G$ embeds in a surface in $\Sbb_0(k)$ (respectively, $\Sbb_1(k)$). The \emph{Euler genus} of $G$ is defined as
\[
\eg(G) = \min\{2\gamma(G), \tilde{\gamma}(G)\}.
\]
 In particular, a graph is planar if and only if its Euler genus is $0$.

\begin{lemma}[Additivity of Euler genus~\cite{SB77}]\label{lem:additive-genus}
The Euler genus of a graph is additive over its $2$-vertex-connected components. More precisely, if $G_1, \ldots, G_k$ are the $2$-vertex-connected components of $G$, then
\[
\eg(G) = \sum_{i=1}^k \eg(G_i).
\]
\end{lemma}
\subsection{A black-box use of the characterization}

Using \Cref{lem:additive-genus}, by applying our characterization as a black box, we show that $\Theta_{\epsilon,\Delta}(\log n)$ is the tight round complexity bound for property testing $\Pcal_\Sigma$.

\begin{lemma}[No hardness witness]\label{lem:nowitness}
For any surface $\Sigma$, $\Pcal_\Sigma$ does not admit any hardness witness.
\end{lemma}

\begin{proof}
Since $\Pcal_\Sigma$ is minor-closed, it can be characterized by a finite set of forbidden minors $\Lcal$. Every planar graph has Euler genus $0$ and is embeddable on any closed surface, so every forbidden minor must be non-planar. In particular, for every $H \in \Lcal$, we have $\eg(H) > 0$.

Suppose for contradiction that $\Pcal_\Sigma$ admits a hardness witness $H \in \Lcal$. Then $\cc(H) \ge 2$. Write $H = H_1 \sqcup \cdots \sqcup H_{\cc(H)}$, where each $H_i$ is a connected component of $H$. There exists an index $i^* \in [\cc(H)]$ such that $\eg(H_{i^*}) > 0$, since otherwise $H$ would be a disjoint union of planar graphs and hence planar, contradicting $H \in \Lcal$.

Since $\eg(H_{i^*}) > 0$, $H_{i^*}$ is not a forest and contains some $2$-vertex-connected component $H'_{i^*}$ with $\eg(H'_{i^*})>0$. 
Now consider any graph $H' \in X(H_{i^*})^t$ with $t > \eg(\Sigma)$. By \Cref{lem:additive-genus}, the Euler genus is additive over 2-vertex-connected components, so
\[
\eg(H') \ge t \cdot \eg(H'_{i^*}) \ge t > \eg(\Sigma).
\]
Thus $H'$ is not embeddable on $\Sigma$, i.e., $H' \notin \Pcal_\Sigma$, contradicting the assumption that $H$ is a hardness witness.
\end{proof}

\surface*

\begin{proof}
By \Cref{lem:nowitness}, the class $\Pcal_\Sigma$ does not admit a hardness witness. Moreover, since forests are embeddable on every closed surface, $\Lcal(\Pcal_\Sigma)$ contains no forest. Therefore, by \Cref{thm: the-characterization}, the round complexity of testing $\Pcal_\Sigma$ is $\Theta_{\epsilon,\Delta}(\log n)$.
\end{proof}

\subsection{An alternative algorithm without knowledge of $\Lcal(\Pcal)$}

Recall that in the algorithm described in~\Cref{sec: efficient-alg}, we set $\epsilon'=\frac{\epsilon}{2|\Lcal(\Pcal)|}$ for the $(\epsilon', \delta)$-decomposition, which already presupposes some knowledge of the list of forbidden minors $\Lcal(\Pcal)$. However, for many minor-closed properties, this set is elusive and poorly understood. This raises a natural question: can we design an efficient algorithm without any knowledge of $\Lcal(\Pcal)$? We answer this question in the affirmative for $\Pcal_{\Sigma}$.

\alternative*

\begin{proof} 
The algorithm follows the same general structure as in~\Cref{sec: efficient-alg}, but uses different parameters. After computing the low-diameter decomposition, each vertex explores its $O_{\epsilon,\Delta}(1)$-radius neighborhood and checks whether the induced subgraph {can be embedded on $\Sigma$}.
 
\paragraph{The algorithm.}
Set $\epsilon'=\frac{\epsilon}{2}$, $\delta=O\!\left(\frac{1}{\epsilon'}\right)$, $\tau=\eg(\Sigma)+1$, and $\alpha=\tau\Delta^{\delta+1}$. Let $\rho$ be an upper bound on the diameter of each group in an $\alpha$-grouping; by~\Cref{obs: grouping}, we may set $\rho=O(\delta\alpha)$. The algorithm proceeds as follows. Each vertex first computes the $(\epsilon',\delta)$-decomposition using~\Cref{lem: lowdiam-decomp}{, applied to the class of $K_q$-minor-free graphs for $q=2\eg(\Sigma)+5$. Euler's formula implies that $K_q$ does not embed on $\Sigma$, so any rejection in this step is sound for $\Pcal_\Sigma$.} Then, every vertex $v$ gathers the topology of its radius-$\rho$ neighborhood $N^\rho(v)$ and outputs {\accept} if and only if {it has not already rejected and $N^\rho(v)$ can be embedded on $\Sigma$. This local embeddability test can be performed by enumerating combinatorial embeddings and requires no forbidden-minor list}.

   \paragraph{Analysis.}
{If $G$ can be embedded on $\Sigma$, then the decomposition step does not reject, and every radius-$\rho$  neighborhood can also be embedded on $\Sigma$, so every vertex outputs {\accept}. Suppose now that $G$ is $\epsilon$-far from being embeddable on $\Sigma$ and that no vertex rejects in the decomposition step. We show that some radius-$\rho$ neighborhood is not embeddable on $\Sigma$.}

Let $E^r$ denote the inter-cluster edges of the $(\epsilon',\delta)$-decomposition $\Ccal$, and fix an $\alpha$-grouping $\Ucal$ with respect to $\Ccal$. As in the proof of~\Cref{lem: efficient}, for each group $U \in \Ucal$, define $E^r(U)=E^r \cap E(G[U])$.
{If $|\Ucal|=1$, then $G$ has diameter at most $\rho$, so every vertex sees the whole graph and rejects. Hence, assume that $|\Ucal|\ge 2$.}

We claim that there exists a group that contains at least $\tau$ clusters of Euler genus at least $1$. Suppose the claim is false. {After removing $E^r$, delete all internal edges of every non-planar cluster. There are fewer than $\tau$ such clusters in each group, and each has at most $\Delta^{\delta+1}$ internal edges. The resulting graph is a disjoint union of planar graphs and isolated vertices, so it embeds on $\Sigma$. The number of additional edges removed is at most}
\[
|\Ucal|\cdot \tau \Delta^{\delta+1}
= |\Ucal|\cdot \alpha
\;\le\; \sum_{U \in \Ucal} |E^r(U)|
\;\le\; |E^r|
\;\le\; \epsilon' |E|.
\]
Here we use that $|E^r(U)| \ge \alpha$ for every group $U$ by~\Cref{obs: grouping}. Together with the $\epsilon'$-fraction of edges removed in the $(\epsilon',\delta)$-decomposition, this implies that $G$ is not $2\epsilon'=\epsilon$-far from being embeddable on $\Sigma$, a contradiction.

{The disjoint union of these $\tau$ cluster subgraphs has Euler genus at least $\tau$ by~\Cref{lem:additive-genus}. This union is a subgraph of the corresponding $G[U]$, so $\eg(G[U])\ge\tau>\eg(\Sigma)$. Since $G[U]$ has diameter at most $\rho$, it is contained in some neighborhood $N^\rho(v)$, which therefore cannot embed on $\Sigma$. Thus, vertex $v$ outputs {\reject}.}

Finally, the round complexity consists of computing the $(\epsilon',\delta)$-decomposition via~\Cref{lem: lowdiam-decomp}, together with brute-force information gathering of the radius-$\rho=\Delta^{O(\delta)}$ neighborhood. Thus, the total round complexity is
\[
O\!\left(\frac{\log n}{\epsilon}\right) + e^{\Delta^{O\left(\frac{1}{\epsilon}\right)}},
\]
matching that of~\Cref{thm: efficient}.
\end{proof}



\section*{AI disclosure} This work was completed before AI tools became powerful at mathematical problem solving. All proofs were developed by the authors. AI tools were used only for polishing the manuscript.

\bibliographystyle{alpha}
\bibliography{references}


\end{document}